# Persistent Kondo correlations in asymptotically free electron spins

Jeongmin Oh[1,2,3], Theo A. Costi[4], F. Stefan Tautz[1,2,3], Ruslan Temirov[1,2,5], Taner Esat[1,2*]

[1] Peter Grünberg Institute (PGI-3), Forschungszentrum Jülich; Jülich, Germany.

[2] Jülich Aachen Research Alliance (JARA), Fundamentals of Future Information Technology; Jülich, Germany.

[3] Experimentalphysik IV A, RWTH Aachen University; Aachen, Germany.

[4] Peter Grünberg Institute (PGI-2), Forschungszentrum Jülich; Jülich, Germany.

[5] Faculty of Mathematics and Natural Sciences, Institute of Physics II, University of Cologne; Cologne, Germany.

[*]Corresponding author: T.E. (t.esat@fz-juelich.de)

**The Kondo temperature sets the energy scale below which conduction electrons screen a localized spin. Far above this scale, the spin approaches asymptotic freedom. However, its exchange coupling to the metal electrons weakens only logarithmically, allowing correlations to persist at temperatures far above the Kondo scale. In this regime, spectral line shapes depend only weakly on the Kondo temperature, making the latter’s experimental determination difficult, if not impossible, thus preventing the placement of the physical system in question on the universal Kondo scaling curve. Here we investigate a tunable class of asymptotically free spin-1/2 impurities, typified by two structurally related upright-standing molecular species on Ag(111). Although attempts to determine the Kondo temperature using conventional approaches fail, a global comparison of millikelvin tunnelling spectra across temperatures and magnetic fields with numerical renormalization group calculations reliably yields extremely small Kondo temperatures of approximately 1 nK and 100 fK, respectively. This not only reveals that an ostensibly free spin retains a measurable imprint of its metallic environment as far as 12 orders of magnitudes above the corresponding many-body energy scale, it also demonstrates that the persistent Kondo correlations of an asymptotically free spin are sufficient to locate any system showing the spin-1/2 Kondo effect on the universal Kondo scaling curve, even if no additional parameters or physical constraints are known or accessible**.

The Kondo effect arises from an antiferromagnetic exchange coupling between a localized magnetic moment and conduction electrons (*1*) and has been explored in systems ranging from quantum dots (*2*) and nanowires (*3*) to individual magnetic atoms and molecules (*4*). Quantum-dot and nanowire experiments have enabled quantitative tests of universal conductance scaling, the approach to the unitary limit, and magnetic-field-induced splitting of the Kondo resonance (*5*, *6*). Scanning tunnelling microscopy and spectroscopy provide complementary, local access to Kondo resonances of individual atoms and molecules on surfaces through the differential conductance (*4*, *7*). Spectroscopic studies of surface-supported Kondo impurities have largely focused on the strong-coupling regime, where the experimental temperature lies below the Kondo temperature and the many-body screened state is well developed (*8*). In this limit, temperature-dependent measurements of the Kondo resonance width (*9–12*) and its splitting in a magnetic field (*13–16*) have served as a primary means of characterizing Kondo physics and identifying unambiguously the intrinsic Kondo temperature.

In the opposite weak-coupling regime, where the experimental temperature $T$ far exceeds the Kondo temperature $T_K$ (*17*, *18*), the Kondo resonance line shape in the differential conductance $dI/dV$ is governed by slow logarithmic dependences, e.g., in its amplitude or in its high energy tails (*19*). Consequently, extracting $T_K$ in the weak coupling limit poses a severe experimental challenge. Previous temperature- and magnetic-field-dependent studies described Kondo spectra in the weak-coupling regime using perturbation theory (*17*). However, the Kondo temperature could only be constrained by an upper bound inferred from magnetic-field-induced splitting, while the quantitative accuracy of the perturbative description remained uncertain. Žonda et al. (*20*) demonstrated that fitting spectral functions calculated with numerical renormalization group (NRG) to experimental spectra measured at a fixed temperature can yield Kondo temperatures in mechanically tunable molecular junctions (*21*, *22*), with magnetic-field-induced splitting and the continuous junction evolution providing additional constraints on the Kondo scale. While this approach has proven effective in the strong-coupling and crossover regimes, its applicability deep in the weak-coupling regime remains less well established, because the spectral dependence on the Kondo temperature becomes increasingly weak. A rare example of a system in the weak-coupling regime where the Kondo scale could be extracted unambiguously are mirror-twin boundaries (MTB) in $MoS_2$ on graphene which host discrete, quantum-confined impurity states (*23*). The experimental observation of the full impurity spectral function in this system, including charge excitations and the Kondo resonance, allowed the microscopic parameters, and hence the Kondo temperature, of the Anderson model to be determined, placing these systems deeply in the weak-coupling regime. NRG simulations of systems such as MTB in $MoS_2$/graphene for which a full set of microscopic parameters is available from experiment have provided stringent tests of Anderson-model predictions in the weak-coupling Kondo regime (*23*, *24*).

In the absence of detailed microscopic information on the impurity states responsible for the Kondo effect, as is the case for most surface induced Kondo systems, an accurate characterization of Kondo physics in the extreme weak-coupling limit poses fundamental experimental and conceptual challenges. Ultimately, this difficulty stems from the asymptotic freedom property (*25*, *26*) of the Kondo effect in this limit, in which the effective exchange interaction between the local spin and the conduction bath decreases only logarithmically slow with increasing energy scale (*27*, *28*) (Fig. 1a). This has the remarkable property that on the one hand, characteristic spectral features of the Kondo effect persist far above the intrinsic Kondo temperature but on the other hand these features depend only weakly on the precise value of the Kondo temperature. As we show here, even magnetic-field-dependent spectra acquired at a single temperature can be emulated with markedly different Kondo temperatures, depending on the measurement temperature, magnetic-field range and experimental energy resolution.

To resolve this ambiguity, we created a family of well-defined yet discretely tunable spin ½ quantum impurity systems that allowed us to perform a global temperature- and field-dependent comparison with NRG calculations, providing quantitative access to universal scaling, logarithmic behavior, and thus the asymptotic freedom in Kondo physics. Specifically, we show that persistent Kondo correlations of asymptotically free electron spins provide enough information to precisely determine the Kondo scale without ambiguity.

## Atomic-scale assembly of quantum impurity systems

For our study, we exploited the manipulation capabilities of the scanning tunnelling microscope (STM) to design Kondo systems in the weak-coupling regime (Methods). Our system of choice consists of upright-standing molecules on surfaces (*29*). Standing molecules are planar metal–molecule complexes that can be raised from a flat-lying adsorption geometry into a metastable upright configuration (*30*), either on a metal surface or at the apex of an STM tip. In this configuration, they can serve as single-electron emitters on the surface (*29*) or as sensors of electric and magnetic fields at the tip (*31–34*). Recently, it was shown that a standing PTCDA (3,4,9,10-perylenetetracarboxylic-dianhydride) molecule on a pedestal of two Ag adatoms on the Ag(111) surface realizes a spin-1/2 system that is well decoupled from the metallic substrate, as evidenced by the Kondo effect (*35*). In that work, the Kondo temperature was determined to be $T_{\mathrm{K}} \approx 290$ mK. At the experimental temperature of $T = 30$ mK the system would thus be in the strong-coupling regime ($T \ll T_K$).

As different planar molecules can be brought into the upright-standing configuration, these structures provide a versatile platform for tuning the parameters of Kondo physics, for example to drive the system into the weak-coupling regime (Fig. 1a). Within the framework of the single-impurity Anderson model (SIAM), the relevant parameters are the single spin-degenerate localized level with energy $\varepsilon_0$, the on-site Coulomb repulsion $U$, and the hybridization $\Gamma$ with the substrate (*36*). For our studies, we chose PTCDA and NTCDA (1,4,5,8-naphthalenetetracarboxylic-dianhydride) as molecular building blocks; in its upright geometry, the latter also becomes a spin-1/2 system (Extended Data Fig. 1). The hybridization with the substrate occurs in essentially the same manner for PTCDA and NTCDA, mediated by the carboxylic oxygen atoms and the pedestal Ag adatoms (Fig. 1b). We can therefore safely assume that the molecule–substrate hybridization is identical for the two systems. By contrast, owing to its smaller molecular size (shorter by approximately 4.2 Å), NTCDA is expected to exhibit a larger Coulomb repulsion. This expectation is supported by a simple argument involving of planar conjugated gas-phase molecules, for which the Coulomb repulsion $U$ is primarily defined by the spatial extent of the delocalized $\pi$-electron system. Interpreted as a molecular charging energy, the Coulomb repulsion becomes $U \sim e^2/2C$, where the electronic self-capacitance $C$ scales approximately with the effective molecular size $a_{\text{eff}}$ (defined as the characteristic lateral extent of the $\pi$-electron system). One therefore obtains $U \propto 1/a_{\text{eff}}$ (*37*). This estimate yields $U_{\text{PTCDA}} \approx 0.65\, U_{\text{NTCDA}}$. We note that in comparison to mechanical junction gating (*20*, *22*) where $U$ and $\Gamma$ are changed simultaneously in a convoluted way, the tuning approach taken here is conceptually more transparent (only $U$ is changed at constant $\Gamma$) and experimentally more reproducible.

## Inconsistencies between estimated Kondo temperatures of NTCDA and PTCDA

Although for our spin-1/2 impurities the exact parameters of the single-impurity Anderson model are not experimentally accessible, we can estimate the ratio of the PTCDA and NTCDA Kondo temperatures. Because the upright-standing molecules are in the local-moment regime (*36*), the Kondo temperature can be calculated using the analytic Haldane expression in the particle–hole symmetric case (*38*),

$$k_{\text{B}} T_{\text{K}} \approx \frac{1}{2} \sqrt{\Gamma U} \, \exp\left(-\frac{\pi U}{8\Gamma}\right). \tag{1}$$

With $U_{\text{PTCDA}} \approx 0.65\, U_{\text{NTCDA}}$ and $\Gamma_{\text{PTCDA}} \approx \Gamma_{\text{NTCDA}}$, this expression implies an exponential suppression of the Kondo temperature for upright-standing NTCDA. Using representative parameter values, this analysis suggests that the Kondo temperature of upright-standing NTCDA is reduced by several orders of magnitude relative to that of PTCDA (at least a factor $10^4$, possibly up to $10^{18}$, depending on the value of $\Gamma$, see Methods). Based on the initial assignment of upright-standing PTCDA to the strong-coupling regime (*35*), one would therefore expect upright-standing NTCDA to be deep in the weak-coupling regime even when investigated at millikelvin temperatures. Accordingly, the low-energy spectroscopic Kondo signature of NTCDA should be strongly suppressed. Surprisingly, however, the measured differential conductance ($dI/dV$) spectra of upright-standing NTCDA and PTCDA exhibit very similar low-energy line shapes and amplitudes (Fig. 1c). If at the experimental temperature of 30 mK PTCDA was indeed in the strong-coupling and NTCDA in the weak-coupling regimes, the spectral width of PTCDA, controlled by $T_{\text{K}}$, should be much larger than that of NTCDA, controlled by $T$ (*23*). Similarly, the amplitude of the PTCDA’s Kondo resonance should be close to the unitary limit of Fermi liquid theory ($\approx 1$, normalized to the quantum conductance), whereas for NTCDA the amplitude would be $\ll 1$ (Extended Data Fig. 2a). The data in Fig. 1c thus reveal a severe inconsistency in our understanding of the Kondo effects in upright-standing PTCDA and NTCDA.

The assignment of standing PTCDA to the strong-coupling regime (*35*) was based on the commonly adapted approach of fitting the zero-field line shape at a single temperature with a Frota function, and independently by determining the magnetic field at which the Kondo resonance first splits, again at a single temperature. As we show in the following section, a more detailed analysis based on field-dependent measurements over a wide range of temperatures resolves the apparent inconsistencies between the line shapes and spectral intensities of upright-standing PTCDA and NTCDA and reveals that both systems are in fact far in the weak-coupling regime.

## Temperature- and field-dependent Kondo resonances in the weak-coupling limit

To pin down the coupling regime for both molecules, we first performed systematic temperature-dependent measurements of the Kondo resonance in the range 30 mK to 1 K (Fig. 2a). As shown in Fig. 2c, the full width at half maximum (FWHM) of the zero-bias resonance increases approximately linearly with temperature across the entire range for both PTCDA and NTCDA, in accordance with the universal linewidth from NRG (*23*). The approximately linear temperature dependence of the FWHM indicates that the resonance width is dominated by thermal broadening rather than by a fixed intrinsic low-energy scale. Such behavior is characteristic of the weak-coupling regime, where the spectral feature arises from incoherent spin-flip scattering of a localized moment, with a scattering strength that depends logarithmically on temperature. In contrast, in the strong-coupling regime the Kondo resonance reflects the formation of a many-body singlet, and its intrinsic width approaches a finite value set by $k_{\mathrm{B}}T_{\mathrm{K}}$, with only weak residual temperature dependence for $T \ll T_{\mathrm{K}}$ (*9*, *39*).

Additional magnetic-field-dependent measurements, carried out for fields up to 200 mT at temperatures between 30 mK and 230 mK (Fig. 2b), revealed that the critical field required to resolve a Zeeman splitting of the resonance increases with temperature (Fig. 2d and Fig. 2e) (Methods). This temperature dependence of the critical splitting field, plotted in Fig. 2d and Fig. 2e for temperatures between 30 mK and 230 mK, can be understood in terms of limited resolution. As the temperature increases, intrinsic thermal broadening of the spectral function obscures the separation of the spin-split components of the resonance, so that progressively larger magnetic fields are required to resolve a splitting. In the strong-coupling regime, by contrast, the critical field is set by the intrinsic Kondo energy scale, $g\mu_{\mathrm{B}}B_c \sim k_{\mathrm{B}}T_{\mathrm{K}}$, and is therefore largely independent of temperature (Extended Data Fig. 2b) (*13*). Taken together, the trends observed in Fig. 2d and Fig. 2e provide compelling evidence that the Kondo resonances in NTCDA *and* PTCDA are both governed by weak-coupling physics.

## Global analysis of Kondo temperatures

We now turn to a quantitative determination of the associated Kondo energy scales. In the weak-coupling regime, however, extracting a reliable value of $T_{\mathrm{K}}$ is inherently subtle. This ambiguity is not solely a consequence of thermal and instrumental broadening, but also reflects a more fundamental property of Kondo physics in this regime. Once energies are expressed in units of the Kondo temperature $T_{\mathrm{K}}$, the low-energy spectral response in the vicinity of the chemical potential is described by a single universal scaling function of the ratios $\mathrm{eV}/k_{\mathrm{B}}T_{\mathrm{K}}$, $T/T_{\mathrm{K}}$, and $g\mu_{\mathrm{B}}B/k_{\mathrm{B}}T_{\mathrm{K}}$. In particular, for temperatures $T$ and energies $eV$ comparable to or larger than $T_{\mathrm{K}}$, the spectral response exhibits the characteristic logarithmic behavior

$$G(eV, T) \propto \frac{1}{\ln^2\left(\frac{\max\{|\mathrm{eV}|, k_{\mathrm{B}}T\}}{k_{\mathrm{B}}T_{\mathrm{K}}}\right)}, \tag{2}$$

implying that the line shape depends only weakly on the precise value of $T_{\mathrm{K}}$ at fixed temperature and magnetic field (*8*, *27*, *28*). Consequently, fitting (even magnetic-field-dependent) experimental data at a single temperature probes only a limited cut through this universal scaling function and does not uniquely constrain the Kondo scale, thus creating the problems discussed in the previous section (Extended Data Fig. 3). To overcome this limitation, we performed a global scaling analysis of the experimental data by fitting NRG spectra simultaneously to measurements taken over a wide range of temperatures and magnetic fields (Methods). Only this combined approach is able to capture the correlated temperature- and magnetic-field evolution of the resonance that is required to uniquely determine the Kondo temperature. In the following, we show that such a global NRG-based analysis yields a consistent and robust estimate of $T_{\mathrm{K}}$ for both PTCDA and NTCDA, providing quantitative access to Kondo physics even deep in the weak-coupling regime.

## Results of the global fit

We now turn to the quantitative results of the global scaling analysis. $dI/dV$ spectra were measured on upright-standing NTCDA and PTCDA molecules at temperatures of 30, 80, 130, 180, and 230 mK, and for each temperature in magnetic fields ranging from 0 to 200 mT (in steps of 20 mT). The complete experimental data sets are shown in Fig. 3. Note the strong temperature dependence of the critical field $B_c$ for the visible splitting of the Kondo resonance, consistent with the calculated universal curve in Extended Data Figure 2b.

To determine the Kondo temperatures, we employed NRG to calculate essentially exact spectra for a wide range of Kondo temperatures ranging from 0.1 fK to 1 K, sampled logarithmically, using exactly the same temperatures and magnetic fields as in the experiment (Methods). For each trial value of $T_{\mathrm{K}}$, we fitted only the experimental spectrum acquired at 30 mK and zero magnetic field with the corresponding NRG spectrum, using an amplitude scaling and a constant offset as fitting parameters. We note that, by adjusting the amplitude and offset, the spectrum at $T = 30$ mK and $B = 0$ can be fitted well with NRG spectra corresponding to very different values of $T_{\mathrm{K}}$ (Extended Data Fig. 3). However, if for each sampled $T_{\mathrm{K}}$ these two parameters are held fixed and applied globally to all NRG spectra associated with that particular $T_{\mathrm{K}}$, the global comparison with experimental data at all temperature and magnetic fields uniquely pins down the Kondo energy scale. To enable a realistic comparison with the experimental data, the calculated NRG spectra were additionally broadened to account for instrumental effects, including the modulation broadening associated with lock-in detection and an effective broadening due to residual electrical noise (Methods).

To quantify the fit quality, we evaluated the root mean square error (RMSE) between the experimental data and the corresponding NRG spectra across the entire data set. The NRG spectra yielding the best overall agreement are shown in Fig. 3 for both PTCDA (panel a) and NTCDA (panel b). To emphasize that only a single Kondo temperature provides a consistent description of the full data set, Fig. 4 displays the RMSE as a function of $T_{\mathrm{K}}$. In both cases, a pronounced minimum is observed, indicating a unique optimum. From this analysis, we obtain $T_{\mathrm{K}} \approx 1$ nK for PTCDA and $T_{\mathrm{K}} \approx 100$ fK for NTCDA. For comparison, third-order perturbative fits reproduce prominent spectral features in a qualitative manner, but yield substantially different Kondo temperatures, highlighting the limitations of this approximation for quantitative scale extraction even in the weak-coupling regime (Supplementary Notes 1 and 2 and Supplementary Figs. 1–4).

It is important to stress that our determination of the Kondo temperature relies on simultaneously fitting the entire data set with the single parameter $T_{\mathrm{K}}$ and a globally applied amplitude and offset. Even complete sets of magnetic-field-dependent spectra measured at a single temperature, let alone individual spectra at fixed $B$ and $T$, can often be reproduced by NRG calculations with very different values of $T_{\mathrm{K}}$ without a significant loss in fitting quality (Extended Data Fig. 3 and 4), reflecting the weak sensitivity of the line shape to the Kondo scale in the weak-coupling regime. This ambiguity becomes even more pronounced at higher temperatures, where thermal broadening suppresses fine spectral features and further reduces the discriminatory power of individual spectra. Only by simultaneously fitting the full temperature and magnetic-field dependence can a unique and reliable value of $T_{\mathrm{K}}$ be obtained.

We note that the Kondo temperatures extracted from the global NRG analysis are in good agreement with the relative trends anticipated from our earlier estimates based on the molecular Coulomb repulsion $U$. In particular, the substantially smaller $T_{\mathrm{K}}$ obtained for NTCDA compared to PTCDA is consistent with the larger on-site Coulomb interaction expected for the smaller molecular backbone, which exponentially suppresses the Kondo scale in the weak-coupling regime.

## Asymptotic freedom

Finally, we address the issue of persistent Kondo correlations. Why does a Kondo resonance remain visible at temperatures many orders of magnitude larger (≈12 orders for NTCDA and ≈8 for PTCDA) than the Kondo scale? This behavior can be understood in terms of asymptotic freedom in the Kondo effect: Although the effective antiferromagnetic exchange coupling between the local spin and the conduction bath decreases with increasing energy scale, it does so only logarithmically. In the weak-coupling regime, the renormalized exchange coupling scales as (*27*)

$$J_{\mathrm{eff}}(T) \propto \frac{1}{\ln(T/T_{\mathrm{K}})}, \tag{3}$$

and the corresponding Kondo contribution to the spectral amplitude scales as (*19*, *40*)

$$A_{\mathrm{K}}(T) \propto \frac{1}{\ln^2(T/T_{\mathrm{K}})}. \tag{4}$$

This robustness of the Kondo effect in the weak-coupling regime, which is a direct consequence of asymptotic freedom, is to be contrasted with the sensitivity of the Kondo effect to temperature and magnetic field in the strong-coupling regime.

Using the Kondo temperatures obtained from our global NRG analysis, Eq. (4) implies that at the experimental base temperature of 30 mK the Kondo resonance retains an amplitude of approximately 0.6% of its strong-coupling value for PTCDA and about 0.3% for NTCDA (Extended Data Fig. 2a). This relative reduction in Kondo amplitude is reflected in the measured $dI/dV$ spectra at 30 mK, where the resonance associated with PTCDA is more intense than that of NTCDA (Fig. 1c). The very slow logarithmic suppression of the amplitude in the asymptotically free weak-coupling regime $T \gg T_K$ ensures that a detectable remnant of the Kondo resonance persists in both systems. Extended Data Fig. 2a shows the calculated universal NRG curve for the amplitude versus $T/T_K$ from the strong-coupling Fermi-liquid regime at $T/T_K \ll 1$ through the crossover regime at $T/T_K \sim 1$ to the weak-coupling regime at $T/T_K \gg 1$, with the data points for upright-standing NTCDA and PTCDA added. Extended Data Fig. 2 also illustrates that for asymptotically free spins a key requirement for the reliable determination of the Kondo scale is the amplitude of the Kondo resonance. Since spectral functions measured in STM are usually scaled by an unknown junction conductivity $G_\mathrm{j}$ (*20*), special care is required to keep $G_\mathrm{j}$ constant when recording the temperature- and field-dependent data set. The class of quantum impurity system investigated in this work principally allows this, even across different molecules. Remarkably, despite their vastly different Kondo temperatures, the global amplitude scaling factors and constant offsets required to match the NRG spectra to the experimental data are nearly identical for PTCDA and NTCDA, differing by only approximately 2% and 5%, respectively. This agreement further underscores the consistency of their description within a common framework of universal Kondo scaling.

The fundamental concept of asymptotic freedom also applies to other cases of strong-interaction physics. An example is quantum chromodynamics, where quarks and gluons behave as weakly interacting particles at high energies (asymptotic freedom within hadrons), while at lower energies (larger length scales) the interactions become strong, leading to the confinement of quarks and gluons into composite hadrons. The present methodology, which as we anticipate can straightforwardly be extended to other classes of quantum impurities and possibly even to other Kondo universality classes beyond the standard spin-½ single-channel Kondo effect, demonstrates how this fundamental concept of strong-interaction physics can be accessed experimentally in a controllable solid-state setting. Beyond the quantitative determination of the Kondo scale, this approach could also help distinguish genuine Kondo resonances from other many-body phenomena with similar spectroscopic signatures, such as spinarons arising from electron-spin-excitation coupling (*41*, *42*). Unlike conventional Kondo systems, purely spinaronic excitations are not expected to exhibit the characteristic universal scaling, offering a potential means of differentiating between these distinct many-body mechanisms. The ability to engineer and quantitatively characterize Kondo impurities in the weak-coupling regime using atomic-scale bottom-up assembly opens new avenues for exploring universal scaling, crossover phenomena, and controlled departures from strong-coupling behavior in quantum impurity systems.

In conclusion, we demonstrated that upright-standing molecular Kondo systems based on PTCDA and NTCDA on Ag(111) exhibit Kondo physics deep in the weak-coupling regime. By combining temperature- and magnetic-field-dependent measurements with a global comparison to numerical renormalization group calculations, we obtained a robust and physically meaningful determination of the Kondo scale that goes beyond the elementary analysis of single-temperature line shapes that is commonly used in the literature.

**Acknowledgements**. Funded by the European Union. Views and opinions expressed are however those of the author(s) only and do not necessarily reflect those of the European Union or the European Research Council Executive Agency. Neither the European Union nor the granting authority can be held responsible for them. This work is supported by ERC grant (QuSINT, 101160588, DOI: 10.3030/101160588). T. A. C. gratefully acknowledges computing time on the supercomputer JURECA (*43*) at Forschungszentrum Jülich under Grant No. JIFF23. We also acknowledge Valentin Maissen for his technical assistance.

**Author contributions.** R.T., F.S.T. and T.E. conceived the research. J.O., R.T. and T.E. carried out the measurements. J.O. and T.E. analyzed the experimental data with input from all authors. T.A.C. performed the NRG and perturbation theory calculations and gave theoretical input. J.O. prepared the figures. The paper was written by J.O., F.S.T. and T.E. with contributions from all authors. All authors contributed to the discussion and interpretation of the results.

**Competing interests.** The authors declare no competing interests.

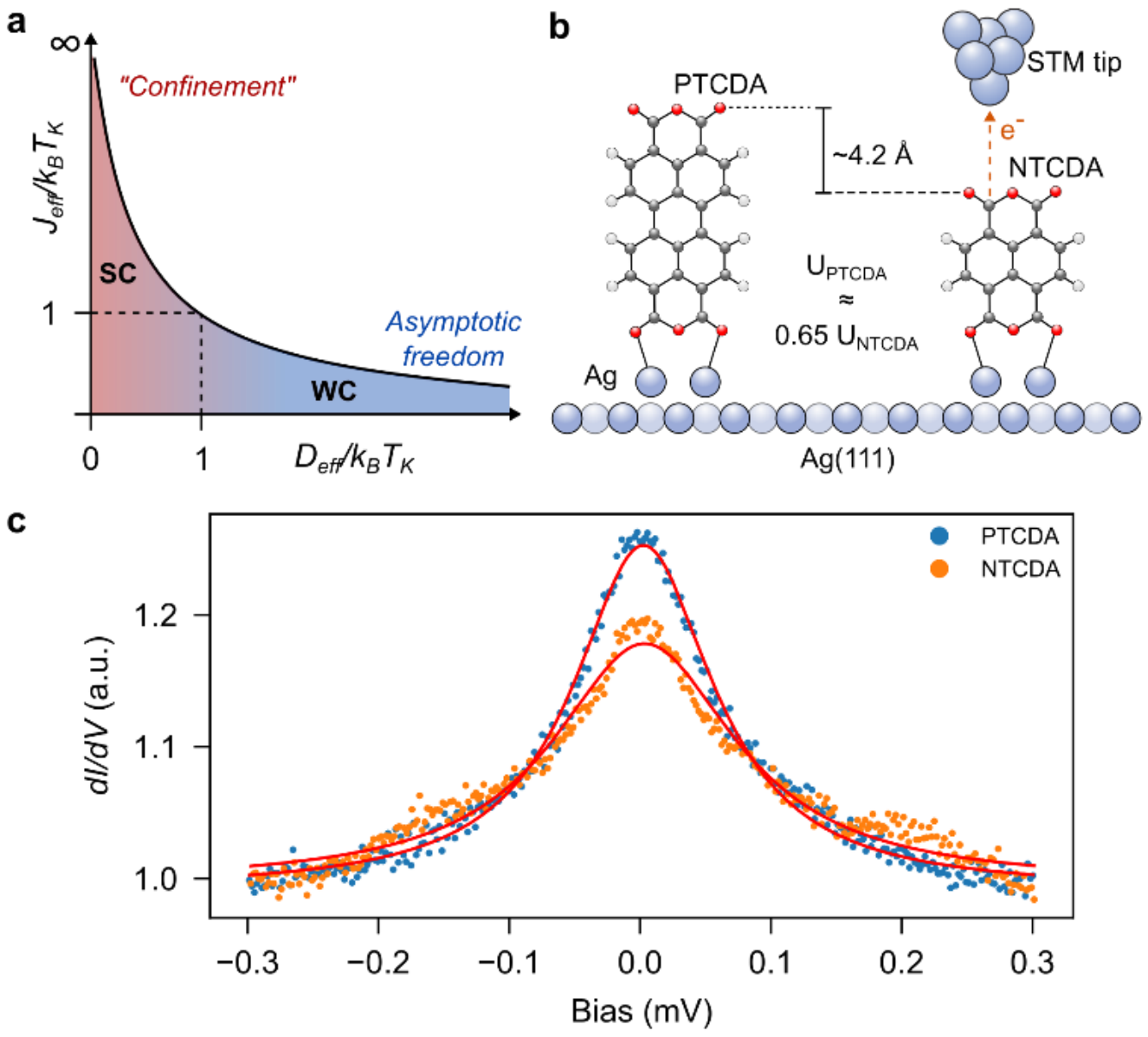

**Figure 1 | Kondo resonance in the weak-coupling regime. a,** Schematic illustration of the crossover from the strong-coupling (SC) regime, characterized by Kondo screening and confinement of the impurity spin into a many-body singlet, to the weak-coupling (WC) regime, where the effective exchange interaction decreases logarithmically with increasing energy scale, reflecting asymptotic freedom. **b,** Schematic side view of upright standing PTCDA and NTCDA molecules on the Ag(111) surface, including the STM tip positioned above the molecule. White, grey, and red spheres represent hydrogen, carbon, and oxygen atoms, respectively. **c**, $dI/dV$ conductance spectra measured on standing PTCDA (blue) and NTCDA (orange) molecules at $T = 30\ \mathrm{mK}$ and $B = 0\ \mathrm{T}$ $(I_\mathrm{T} = 70\ \mathrm{pA}, V = 1\ \mathrm{mV}, V_\mathrm{mod} = 20\ \mu\mathrm{V})$. The red curves show fits based on a Lorentzian line shape.

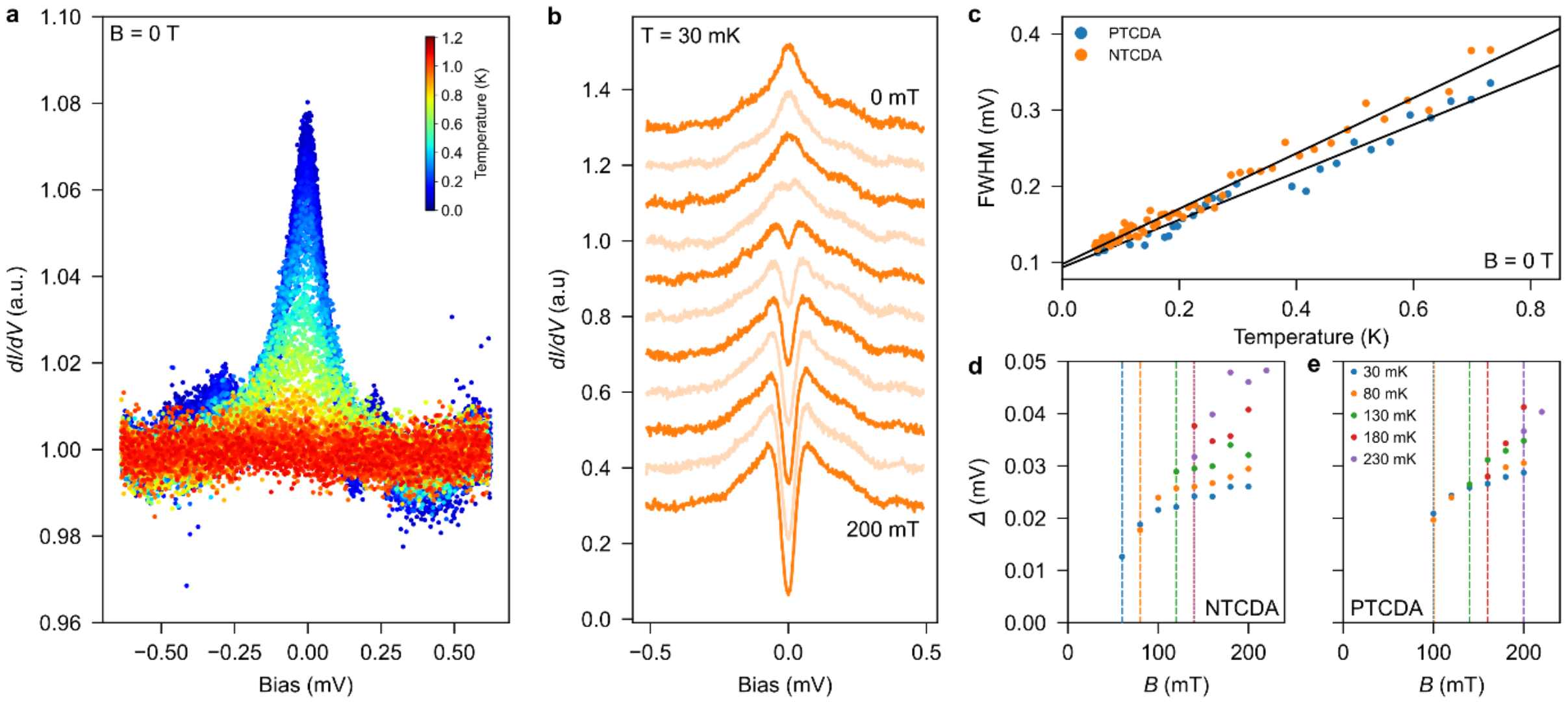

**Figure 2 | Temperature and magnetic-field dependence of the Kondo resonance. a,** $dI/dV$ spectra measured on a standing NTCDA molecule for temperatures ranging from 30 mK to 1.08 K $(I_{\mathrm{T}} = 50\ \mathrm{pA}, V = 1\ \mathrm{mV}, V_{\mathrm{mod}} = 40\ \mathrm{\mu V}, B = 0\ \mathrm{T})$. The data were recorded fully automatically every 20 minutes during the warm-up of the adiabatic demagnetization refrigerator (ADR) over a total duration of approximately 48 hours. **b,** $dI/dV$ spectra measured on a standing NTCDA molecule for magnetic fields ranging from 0 to 200 mT in 20 mT steps at $T = 30\ \mathrm{mK}$ $(I_{\mathrm{T}} = 70\ \mathrm{pA}, V = 1\ \mathrm{mV}, V_{\mathrm{mod}} = 20\ \mathrm{\mu V})$. The spectra are vertically offset for visual clarity. **c,** FWHM of the Kondo resonance extracted from the temperature-dependent measurements shown in **a** for NTCDA and for PTCDA. The solid black lines indicate linear fits to the extracted widths. **d** and **e,** Zeeman splitting energy $\Delta$ extracted from the magnetic-field-dependent $dI/dV$ spectra for NTCDA and for PTCDA, respectively. Vertical dashed lines mark the magnetic fields at which splitting of the Kondo resonance first becomes resolvable at each temperature.

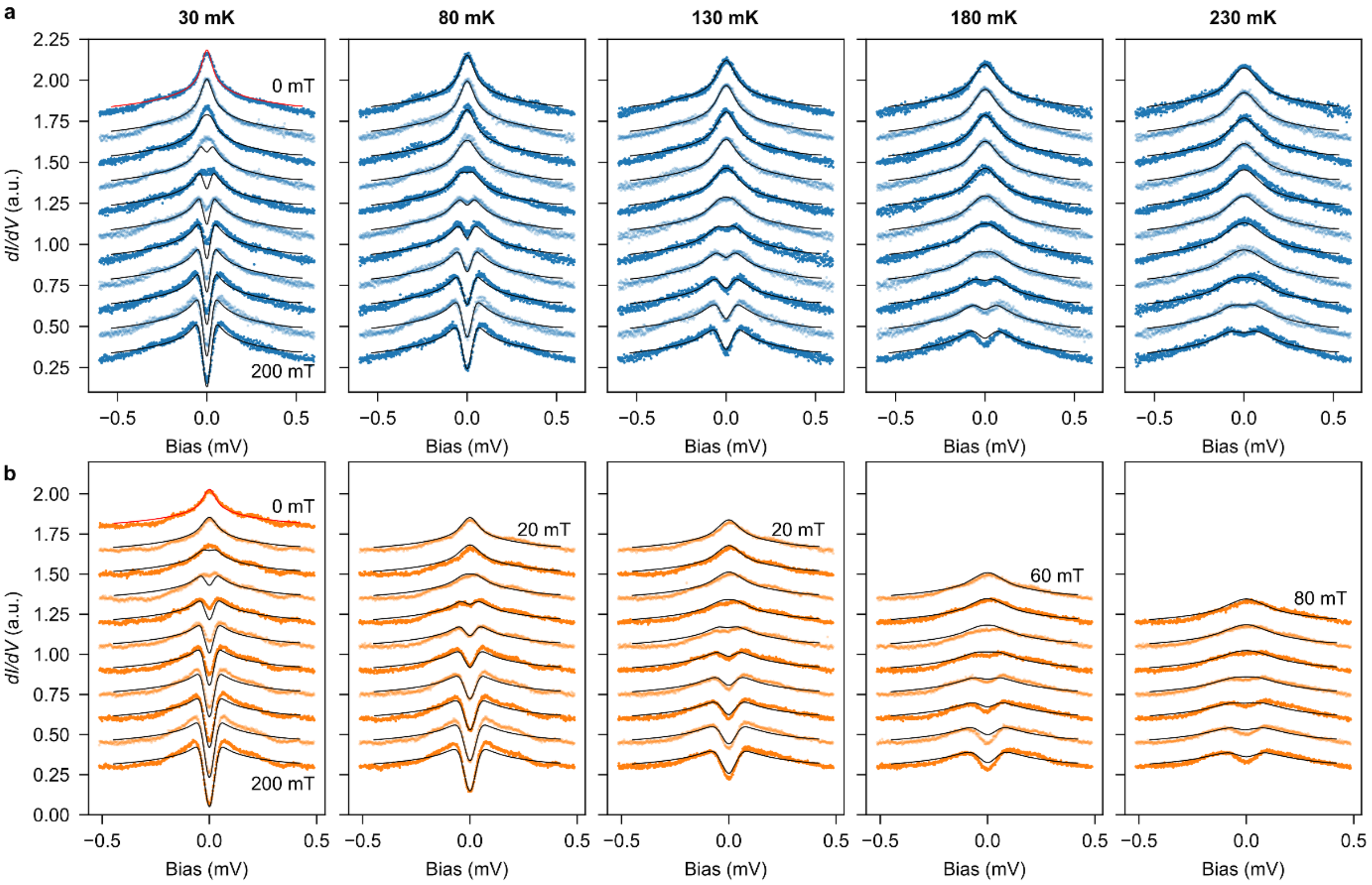

**Figure 3 | Scaling analysis of the Kondo temperature using NRG. a,** Normalized $dI/dV$ spectra measured on a standing PTCDA molecule as a function of magnetic field, varied from 0 to 200 mT in 20 mT steps, for different experimental temperatures ($I_{\mathrm{T}} = 70\,\mathrm{pA}, V = 1\,\mathrm{mV}, V_{\mathrm{mod}} = 20\,\mathrm{\mu V}$). From left to right, the panels correspond to temperatures increasing from 30 mK to 230 mK in 50 mK steps. The solid lines show the numerical renormalization group (NRG) spectra yielding the best overall agreement with the experimental data for a Kondo temperature of $T_{\mathrm{K}} = 1\,\mathrm{nK}$. A single global amplitude scaling and constant offset, determined from the spectrum at $T = 30\,\mathrm{mK}$ and $B = 0$, were used for all spectra. The experimental and calculated spectra are vertically offset for visual clarity. **b,** Same as **a**, but for a standing NTCDA molecule. The solid lines show the NRG spectra yielding the best overall agreement with the experimental data for $T_{\mathrm{K}} = 100$ fK.

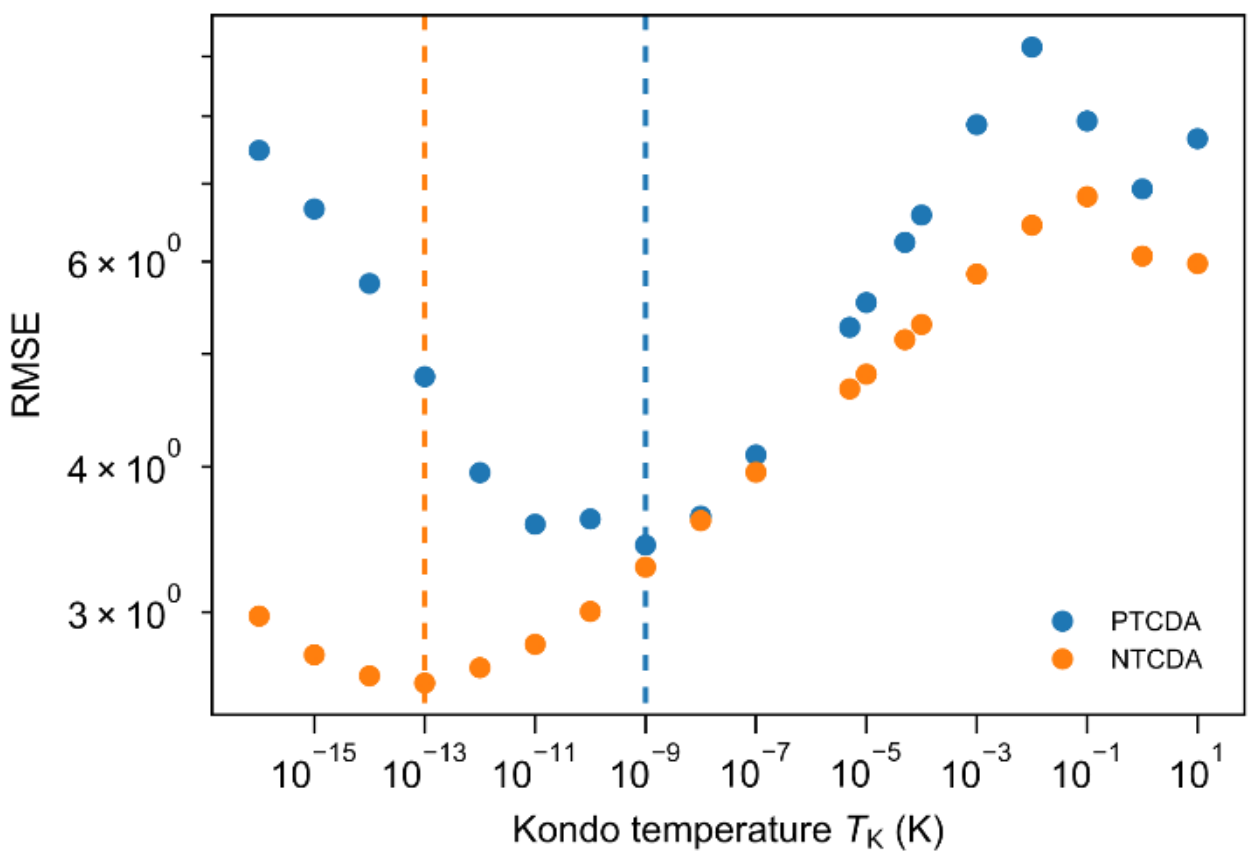

**Figure 4 | Unique determination of the Kondo temperature from global spectral fitting.** Root mean square error (RMSE) between the experimental data and the corresponding numerical renormalization group (NRG) spectra across the full data set shown in Fig. 3, plotted as a function of the Kondo temperature $T_K$. A minimum is observed at $T_K \approx 1\,\text{nK}$ for PTCDA and $T_K \approx 100\,\text{fK}$ for NTCDA, indicating a unique optimum in each case. The change around $T \approx 100\,\text{mK}$ marks the crossover from the weak- to the strong-coupling regime, where $T$ becomes comparable to $T_K$. We note that in this range the NRG spectra no longer exhibit splitting of the Kondo resonance for magnetic fields up to 200 mT. The resulting fluctuations in the RMSE reflect the way the error metric weights deviations across the full spectrum, as a broad unsplit Kondo resonance can approximate the overall experimental line shape better than a split theoretical spectrum with an incorrect peak separation, width, or spectral-weight distribution.

# Methods

**Sample preparation.** The Ag(111) surface was cleaned by repeated cycles of $Ar^+$ sputtering and annealing to 800 K under ultra-high-vacuum conditions. Submonolayer films of PTCDA or NTCDA were deposited from a home-built Knudsen cell onto the clean Ag(111) surface at room temperature. After deposition, the sample was cooled to 150 K and subsequently transferred into the scanning tunnelling microscope (STM).

**STM and STS measurements.** The experiments were performed in a home-built millikelvin scanning tunnelling microscope that employs adiabatic demagnetization refrigeration (ADR) of magnetocaloric materials to reach temperatures below 30 mK (*44*). The ADR scheme enables precise control of the operating temperature between 30 mK and 1 K, with an rms stability of up to 7 µK. For STM/STS measurements, magnetic fields of up to 8 T can be applied perpendicular to the sample surface. A PtIr tip was used and treated *in situ* by controlled voltage pulses and indentations into the clean Ag surface, resulting in a clean, Ag-terminated tip. Tip cleanliness was verified by measuring the characteristic spectroscopic signature of the Ag(111) surface state. Differential conductance ($dI/dV$) spectra were acquired using a conventional lock-in technique, with the feedback loop disabled and an ac modulation voltage of $V_{\mathrm{mod}} = 20\ \mathrm{\mu V}$ at a frequency of $f_{\mathrm{mod}} = 187$ Hz, unless stated otherwise.

**Fabrication of standing molecules.** Upright-standing molecular nanostructures were fabricated in three steps using controlled atom and molecule manipulation with the STM tip. A detailed description of the assembly procedure is provided in Ref. (*29*). First, two Ag adatoms were laterally manipulated and attached to the two carboxylic oxygen atoms on one short side of a PTCDA or NTCDA molecule. Subsequently, the STM tip was approached toward one of the pristine carboxylic oxygen atoms on the opposite side of the molecule until a covalent bond formed. The tip was then retracted along a curved three-dimensional trajectory, causing the molecule to rise into the vertical. Finally, the tip was withdrawn vertically until the tip–molecule bond ruptured. At the end of this procedure, the molecule remained in the upright-standing configuration on the pedestal of two Ag adatoms. The fabrication protocol was identical for PTCDA and NTCDA.

**Estimate of the relative Kondo temperatures.** To estimate the relative Kondo temperatures of upright standing PTCDA and NTCDA, we employed the analytic Haldane expression for the single-impurity Anderson model in the local-moment and particle–hole symmetric regime (*38*),

$$k_{\mathrm{B}}T_{\mathrm{K}} \approx \frac{1}{2}\sqrt{\Gamma U}\,\exp\left(-\frac{\pi U}{8\Gamma}\right). \tag{5}$$

We assumed that the molecule–substrate hybridization $\Gamma$ is the same for upright-standing PTCDA and NTCDA, consistent with their identical bonding geometry via carboxylic oxygen atoms and Ag adatom pedestals. We estimate $\mathit{\Gamma}$ to lie in the range 5–20 meV, based on the FWHM of the PTCDA LUMO resonance measured in $dI/dV$ spectra (*45*). For PTCDA, we adopt the approximate value $U_{\mathrm{PTCDA}} \approx 1\ \mathrm{eV}$, reported in Ref. (*37*). The size-based estimate $U_{\mathrm{PTCDA}}/U_{\mathrm{NTCDA}} \approx 0.65$ then yields $U_{\mathrm{NTCDA}} \approx 1.54\ \mathrm{eV}$.

The corresponding ratio of Kondo temperatures is given by

$$\frac{T_{\mathrm{K}}^{\mathrm{NTCDA}}}{T_{\mathrm{K}}^{\mathrm{PTCDA}}} \sim \sqrt{\frac{U_{\mathrm{NTCDA}}}{U_{\mathrm{PTCDA}}}}\exp\left(-\frac{\pi}{8\Gamma}(U_{\mathrm{NTCDA}} - U_{\mathrm{PTCDA}})\right). \tag{6}$$

Depending on the value of the hybridization $\Gamma$, this equation predicts a suppression of $T_{\mathrm{K}}$ for upright-standing NTCDA by several orders of magnitude relative to PTCDA, ranging from approximately 18 orders of magnitude for $\Gamma \approx 5\ \mathrm{meV}$ to 4–5 orders of magnitude for $\Gamma \approx 20\ \mathrm{meV}$. The large width of this range reflects the exponential sensitivity of the Kondo scale to the ratio $U/\Gamma$.

**Extraction of the Zeeman splitting.** To quantitatively extract the energy $\Delta$ of the Zeeman splitting (Fig. 2 d and e), we analyzed the magnetic-field-dependent $dI/dV$ spectra following a procedure adapted from our previous work (*35*). The measured $dI/dV$ spectra acquired on the upright-standing molecules were first smoothed using a Savitzky–Golay filter, which performs a local polynomial fit within a sliding window.

Subsequently, we computed the numerical second derivative, $d^2I/dV^2$. In the resulting spectra, extrema correspond to the points of steepest slope in the original $dI/dV$ data, associated with the onset of inelastic spin-flip excitations that emerge upon Zeeman splitting. The peak positions at positive and negative bias voltages, denoted $x_p$ and $x_n$, respectively, were determined by fitting the corresponding features with Gaussian functions. The Zeeman splitting energy was then extracted as $\Delta = \frac{|x_p|+|x_n|}{2}$. An example of this analysis procedure is shown in Extended Data Fig. 5.

**Extraction of the resonance width.** To estimate the FWHM of the Kondo resonance at zero bias (Fig. 2c), we fitted the differential conductance spectra with Lorentzian and Frota line shapes, two phenomenological approaches commonly used in Kondo spectroscopy (*11*). Although neither rigorously describes the weak-coupling line shape, both yield consistent temperature dependences of the extracted FWHM. We also extracted the FWHM directly from the spectra as the separation between the two bias voltages at which the conductance reaches half the peak height above the background. The resulting widths agree with those obtained from the fits, revealing the robustness of the observed broadening trend against the extraction method.

In the Lorentzian approach, the resonance was modeled as

$$G_{\mathrm{L}}(V) = G_0 + A \frac{\gamma_{\mathrm{L}}}{(eV - eV_0)^2 + \gamma_{\mathrm{L}}^2}, \tag{7}$$

where $G_0$ is a constant background offset, $A$ is the resonance amplitude, $V_0$ is the resonance position, and $\gamma_{\mathrm{L}}$ is the half width at half maximum (HWHM) of the Lorentzian. With this definition, the full width at half maximum is $\mathrm{FWHM}_{\mathrm{L}} = 2\gamma_{\mathrm{L}}$. In parallel, the spectra were also fitted using the Frota line shape (*46*),

$$G_{\mathrm{F}}(V) = G_0 + A \,\mathrm{Re}\left[\sqrt{\frac{i\Gamma_{\mathrm{F}}}{i\Gamma_{\mathrm{F}} + eV}}\right], \tag{8}$$

for which the FWHM is related to the width parameter by $\mathrm{FWHM} \approx 5.084\,\Gamma_{\mathrm{F}}$.

To account for instrumental broadening due to lock-in detection, both line shapes were convolved with the modulation broadening function

$$\chi_{\text{lock-in}}(V) = \begin{cases} \frac{2}{\pi V_{\mathrm{mod}}^2}\sqrt{V_{\mathrm{mod}}^2 - V^2}, & |V| \leq V_{\mathrm{mod}}, \\ 0, & \text{otherwise}, \end{cases} \tag{9}$$

where $V_{\mathrm{mod}}$ is the amplitude of the applied ac modulation voltage. The measured conductance is thus given by the convolution (*11*)

$$G_{\mathrm{meas}}(V) = \int_{-\infty}^{+\infty} G(V')\,\chi_{\text{lock-in}}(V - V')\,dV'. \tag{10}$$

This convolution was performed numerically for each fit in Fig. 2c, ensuring that the extracted FWHM values reflect the intrinsic width.

**Estimate of electrical noise broadening.**

In addition to lock-in modulation, the experimental energy resolution at millikelvin temperatures is limited by electrical noise coupled into the tunnelling junction. Josephson tunnelling spectroscopy provides a sensitive measure of this environmental broadening (*47–49*). In previous work on our STM, we characterized this effect using $P(E)$ theory (*49*), obtaining a $P(E)$ peak with an equivalent FWHM of approximately 34 µV. We did not observe any significant temperature dependence of this broadening over the relevant temperature range (*49*). In the present work, this broadening was approximated by a temperature-independent Gaussian line shape with a FWHM of 35 µV and included as an additional convolution when comparing the calculated NRG spectra with the experimental data.

**Temperature control and measurement using adiabatic demagnetization refrigeration.**

Temperature-dependent measurements of the Kondo resonance in zero magnetic field were performed in single-shot mode using adiabatic demagnetization refrigeration (ADR). In this mode, the external magnetic field was first reduced to zero, after which the system was allowed to warm up slowly from the base temperature of approximately 30 mK. Single-shot operation ensures that no additional stray magnetic fields are present in the sample region originating from either the ADR cooling pill or the ADR magnet, as discussed in Ref. (*44*). This mode was used for all temperature-dependent measurements of the Kondo resonance in the absence of an applied magnetic field.

For magnetic-field-dependent measurements, the temperature was stabilized at selected millikelvin setpoints by actively regulating the ADR. Temperature stabilization was achieved using a software-based feedback loop that receives input from a temperature sensor mounted at the STM stage and adjusts the current flowing through the ADR magnet coil accordingly. The ADR magnet is not equipped with compensation coils to suppress stray magnetic fields in the sample region. The stray field at the sample position is approximately 20 times smaller than the maximum field of the ADR magnet.

In practice, magnetic fields of less than 50 mT are required to stabilize temperatures around 80 mK, and fields below 150 mT are sufficient to reach 230 mK, the highest temperature used in the present experiments (Fig. 3). The resulting stray fields at the sample position therefore amount to approximately 2.5-7.5 mT at elevated stabilized temperatures. These stray fields correspond to Zeeman energies of approximately 0.29 μeV (≈3 mK) for 2.5 mT and 0.87 μeV (≈10 mK) for 7.5 mT, assuming $g \approx 2$. These energy scales lie at the edge of detectability given the effective energy resolution of the mK STM and therefore do not influence the observed temperature-dependent trends in the magnetic-field-induced splitting of the Kondo resonance. Moreover, they are smaller than the magnetic-field increments of 20 mT used in the measurements.

**Numerical renormalization group calculations.** The NRG calculations follow established procedures described in detail elsewhere (see Refs. (*8*, *28*, *50*, *51*)). Here we briefly summarize the approach as used in the present work. The physical system is described by the single-impurity Anderson model, which is mapped onto an equivalent semi-infinite linear chain and solved by iterative diagonalization. The Hamiltonian takes the form

$$H = \sum_{\sigma} \varepsilon_{\sigma} n_{\sigma} + U n_{\uparrow} n_{\downarrow}$$

$$+ V \sum_{\sigma} \left( f_{0\sigma}^{\dagger} d_{\sigma} + \text{h.c.} \right) + \sum_{n=0}^{\infty} \sum_{\sigma} t_n \left( f_{n\sigma}^{\dagger} f_{n+1\sigma} + \text{h.c.} \right), \tag{11}$$

where $d_{\sigma}^{\dagger}$ ($d_{\sigma}$) creates (annihilates) an electron with spin $\sigma$ on the impurity, $n_{\sigma} = d_{\sigma}^{\dagger} d_{\sigma}$ is the corresponding occupation operator, and $\varepsilon_{\sigma} = \varepsilon_d - \sigma g \mu_{\text{B}} B/2$ is the spin-dependent impurity level energy relative to the Fermi energy, with $\sigma = \pm 1$. Here, $U$ denotes the on-site Coulomb repulsion, $g$ the Landé factor, $\mu_{\text{B}}$ the Bohr magneton and $B$ the applied magnetic field. The impurity couples to the first site of the Wilson chain through the hybridization matrix element $V$, while $f_{n\sigma}^{\dagger}$ ($f_{n\sigma}$) creates (annihilates) a conduction electron at chain site $n$. The hopping amplitudes $t_n$ describe the coupling between neighboring sites. For a constant conduction-electron density of states $\rho$, the hybridization strength is given by $\Gamma = 2\pi\rho V^2$.

The NRG procedure consists in iteratively diagonalizing a sequence of truncated Hamiltonians defined on progressively lower energy scales $t_n \sim D\Lambda^{-n/2}$, where $D$ is the bandwidth and $\Lambda > 1$ is the logarithmic discretization parameter. This logarithmic discretization separates the wide range of energy scales inherent to the Kondo problem and allows thermodynamic and dynamical quantities to be computed non-perturbatively over all relevant temperatures and energies. In particular, NRG yields essentially exact results for the impurity spectral function $A(\omega, T, B)$, which forms the basis for comparison with experiment.

The Kondo temperature $T_{\mathrm{K}}$ used in the NRG calculations is defined through the zero-temperature, zero-field impurity magnetic susceptibility, $\chi(0) = \frac{(g\mu_{\mathrm{B}})^2}{4k_{\mathrm{B}}T_{\mathrm{K}}}$, where $\chi(0)$ denotes the impurity magnetic susceptibility of the Anderson impurity model. This susceptibility-based definition provides a well-defined, physically motivated and model-independent Kondo energy scale. Defining $T_K$ through an objective physical criterion is essential for the global analysis performed here, in which the same value of $T_{\mathrm{K}}$ is required to describe the full temperature- and magnetic-field-dependent data set consistently. The $T_K$ defined in this way is related to the Kondo scale defined as the halfwidth of the zero temperature Kondo resonance, $\Gamma_K$ , via $\Gamma_K = \pi k_B T_K/2$ , see SM Note 12 in Ref. (*23*). Since the focus is on characterizing the universal field and temperature dependence of the Kondo resonance, all calculations were carried out at particle-hole symmetry $\varepsilon = -U/2$. For a given fixed $T_K$ , $U/\Gamma$ is chosen appropriately, by choosing either $U$ or $\Gamma$ to reproduce $T_K$. We checked that the spectra in the experimentally relevant range ± 0.5 mV around the Kondo resonance are independent of whether $U$ or $\Gamma$ is fixed, i.e., the impurity states have negligible influence on the Kondo resonance within the relevant experimental range of voltages (Extended Figure 6). For the NRG calculations that were actually used to compare with experiment, we employed a fixed $\Gamma$ for a given $T_K$ , i.e., $U$ (and thus $\varepsilon = -U/2$) was adjusted appropriately to obtain the chosen $T_K$.

To compare the NRG results with the experimental differential conductance spectra, the calculated spectral functions were broadened as described above to account for experimental energy resolution. This includes modulation broadening arising from the lock-in detection scheme and broadening due to electrical noise. The broadened NRG spectra were then fitted directly to the experimental $dI/dV$ data using a single global amplitude scaling and a constant offset, as described in the main text. No additional fitting parameters were introduced for individual temperatures or magnetic fields.

**Data availability**. All data presented in this study are available on the Jülich Data Repository at XYZ.

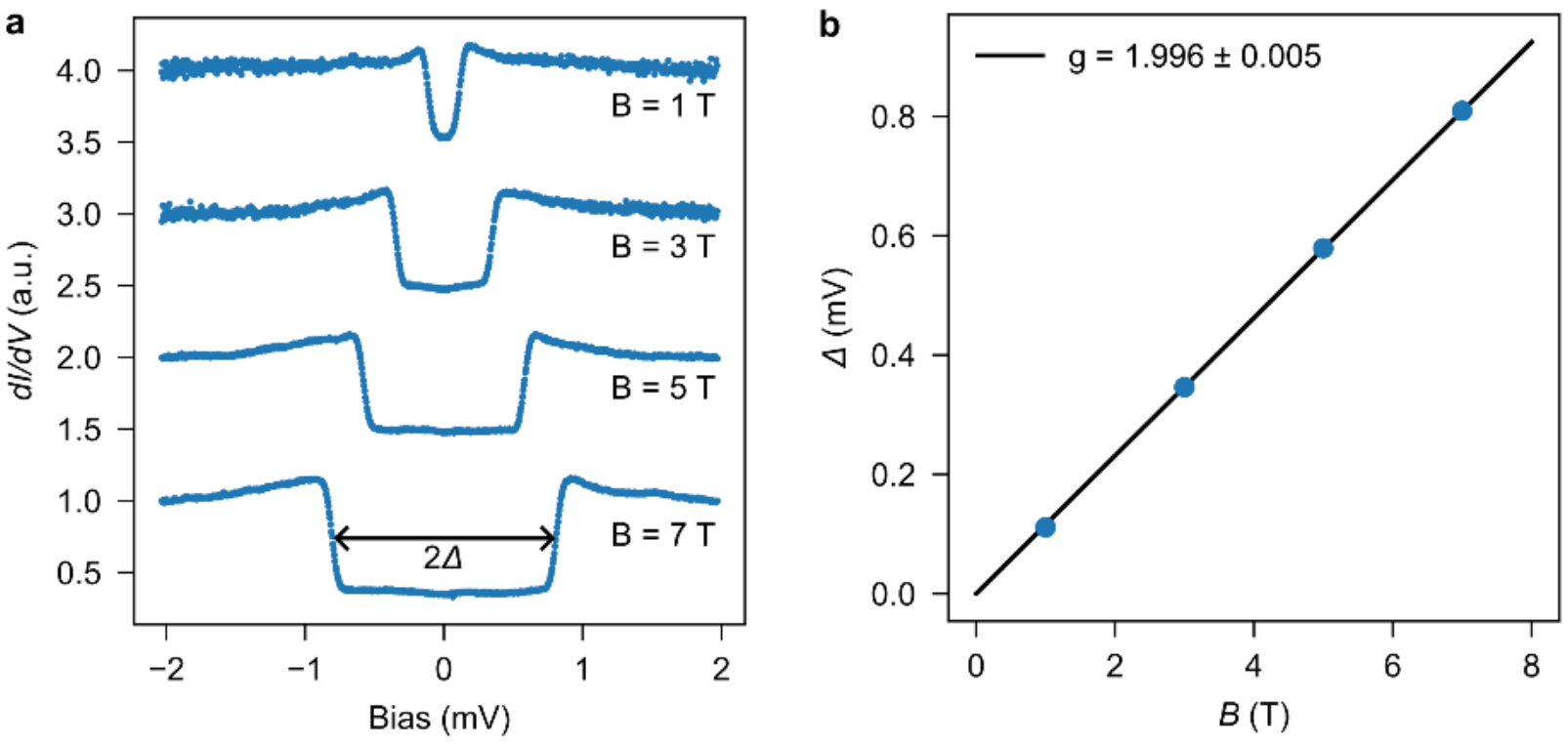

**Extended Data Fig. 1 | g-factor of standing NTCDA.** **a,** $dI/dV$ spectra measured on a standing NTCDA molecule at different magnetic fields $B$ at $T = 30\,\mathrm{mK}$ ($I_{\mathrm{T}} = 50\,\mathrm{pA}, V = 2\,\mathrm{mV}, V_{\mathrm{mod}} = 40\,\mu\mathrm{V}$). The spectra are vertically offset for visual clarity. **b,** Zeeman energy $\Delta$ extracted from the $dI/dV$ spectra in **a** as a function of magnetic field. The black line shows a linear fit according to $\Delta = g\,\mu_{\mathrm{B}}B$. The best least-squares fit yields a $g$-factor of $g = 1.996 \pm 0.005$.

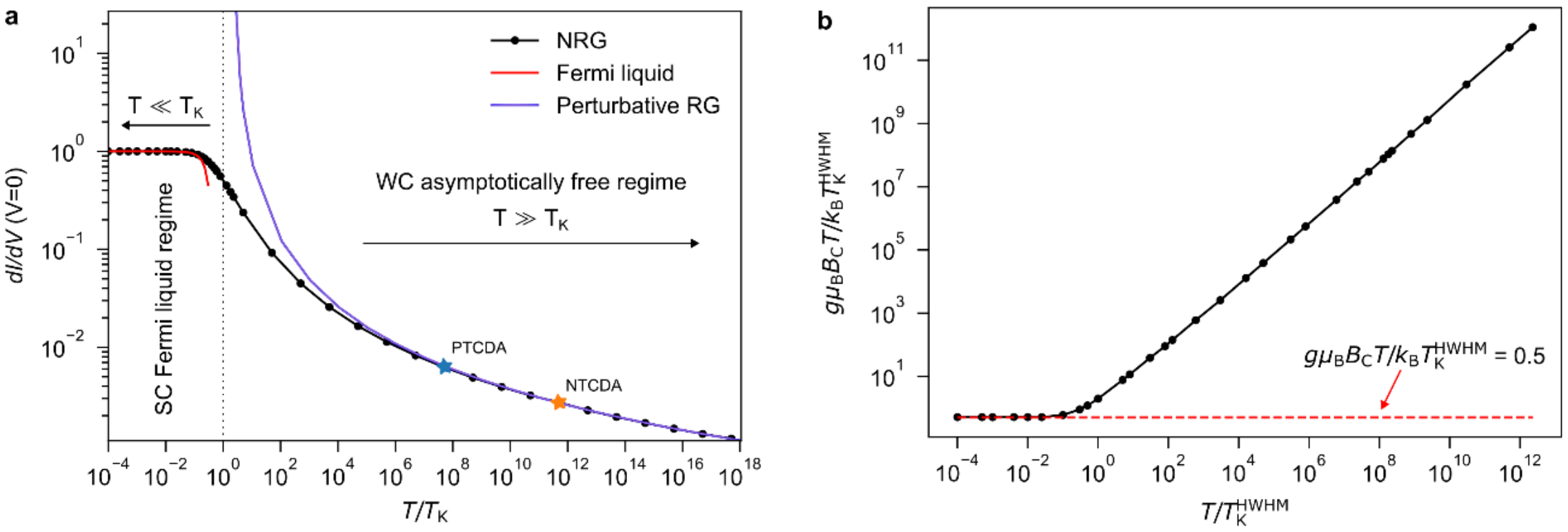

**Extended Data Fig. 2 | Universal scaling of the Kondo resonance across the strong- and weak-coupling regimes.** **a,** Universal temperature dependence of the zero-bias differential conductance, $dI/dV(E = eV = 0)$, calculated using NRG as a function of $T/T_{\mathrm{K}}$. The scaling curve spans the strong-coupling Fermi-liquid regime $T/T_{\mathrm{K}} \ll 1$ and the asymptotically free weak-coupling regime $T/T_{\mathrm{K}} \gg 1$, recovering the known Fermi-liquid behavior $dI/dV(V = 0) = 1 - (\pi^4/16)(T/T_K)^2$ at low temperatures and the perturbative renormalization-group result $dI/dV(0) = (3\pi^2/16)/\ln^2(wT/T_K)$ at high temperatures, where $w \approx 0.4128$ is the Wilson number relating the strong coupling Kondo scale $T_K$ to the perturbative RG Kondo scale $T_K$’ via $T_K = T_K’/w$. The universal behavior in the asymptotically free regime is valid for $T_K \ll T \ll E_c$, where $E_c$ (of order the Coulomb repulsion $U$) is the scale for the onset of charge fluctuations in the symmetric Anderson model. At higher temperatures, a rapid approach to free spin behavior occurs. For the Kondo model, $E_c$ is the band width. The positions of the PTCDA (blue) and NTCDA (orange) data points were obtained using the universal NRG scaling function, together with the Kondo temperatures and global amplitude scaling factors extracted from the experimental fits. **b,** Universal temperature dependence of the critical magnetic field $B_{\mathrm{c}}$ required to resolve the Zeeman splitting of the Kondo resonance, calculated using NRG. Here, $T_{\mathrm{K}}^{\mathrm{HWHM}}$ denotes the energy scale defined by the half width at half maximum (HWHM) of the zero-temperature Kondo resonance and is related to the Kondo temperature used in the main text by $k_{\mathrm{B}}T_{\mathrm{K}}^{\mathrm{HWHM}} = \pi k_{\mathrm{B}}T_{\mathrm{K}}/2$. In the strong-coupling limit $T \ll T_{\mathrm{K}}^{\mathrm{HWHM}}$, the relation $g\mu_{\mathrm{B}}B_{\mathrm{c}} = \frac{1}{2}k_{\mathrm{B}}T_{\mathrm{K}}^{\mathrm{HWHM}}$ (red dashed line) is recovered (*13*), whereas in the weak-coupling regime $T \gg T_{\mathrm{K}}^{\mathrm{HWHM}}$, the critical field increases approximately linearly with temperature.

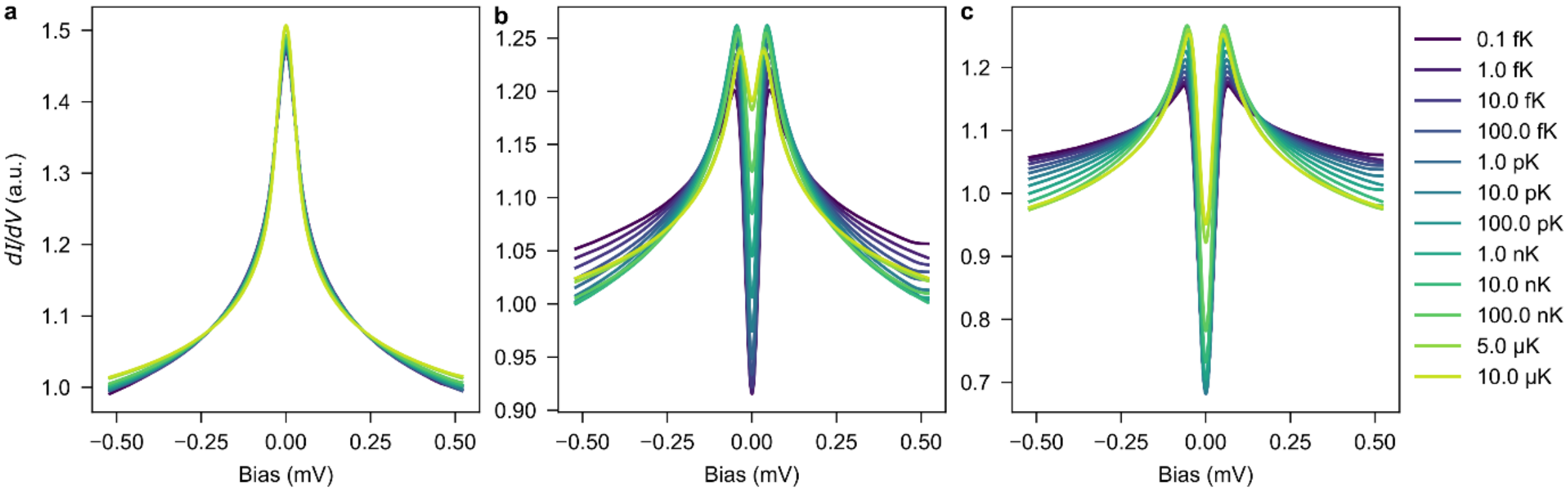

**Extended Data Fig. 3 | Limited sensitivity of individual Kondo spectra to the Kondo temperature in the weak-coupling regime. a–c,** NRG spectra calculated at $T = 30\ \mathrm{mK}$ for Kondo temperatures ranging from $T_\mathrm{K} = 0.1\ \mathrm{fK}$ to $10\ \mu\mathrm{K}$, at magnetic fields of **a,** $B = 0$, **b,** $B = 100\ \mathrm{mT}$, and **c,** $B = 200\ \mathrm{mT}$. The NRG spectra shown have been broadened to account for lock-in modulation and residual electrical noise, as described in the Methods section. The spectra were scaled in amplitude and shifted by a constant offset to maximize their overlap, essentially mimicking the fitting procedure when applied to individual experimental spectra. **a,** At zero field, the spectra are nearly indistinguishable across the entire range of Kondo temperatures. **b,** At intermediate magnetic fields, variations in peak height and dip depth introduce a stronger dependence on $T_\mathrm{K}$. However, even in this regime, spectra corresponding to Kondo temperatures differing by two to three orders of magnitude differ by only a few percent. **c,** At higher magnetic fields, the spectra become increasingly similar again, further reducing their sensitivity to $T_\mathrm{K}$. Consequently, fitting individual spectra can constrain the range of possible Kondo temperatures but cannot reliably determine $T_\mathrm{K}$, highlighting the need for a global analysis of temperature- and magnetic-field-dependent spectra.

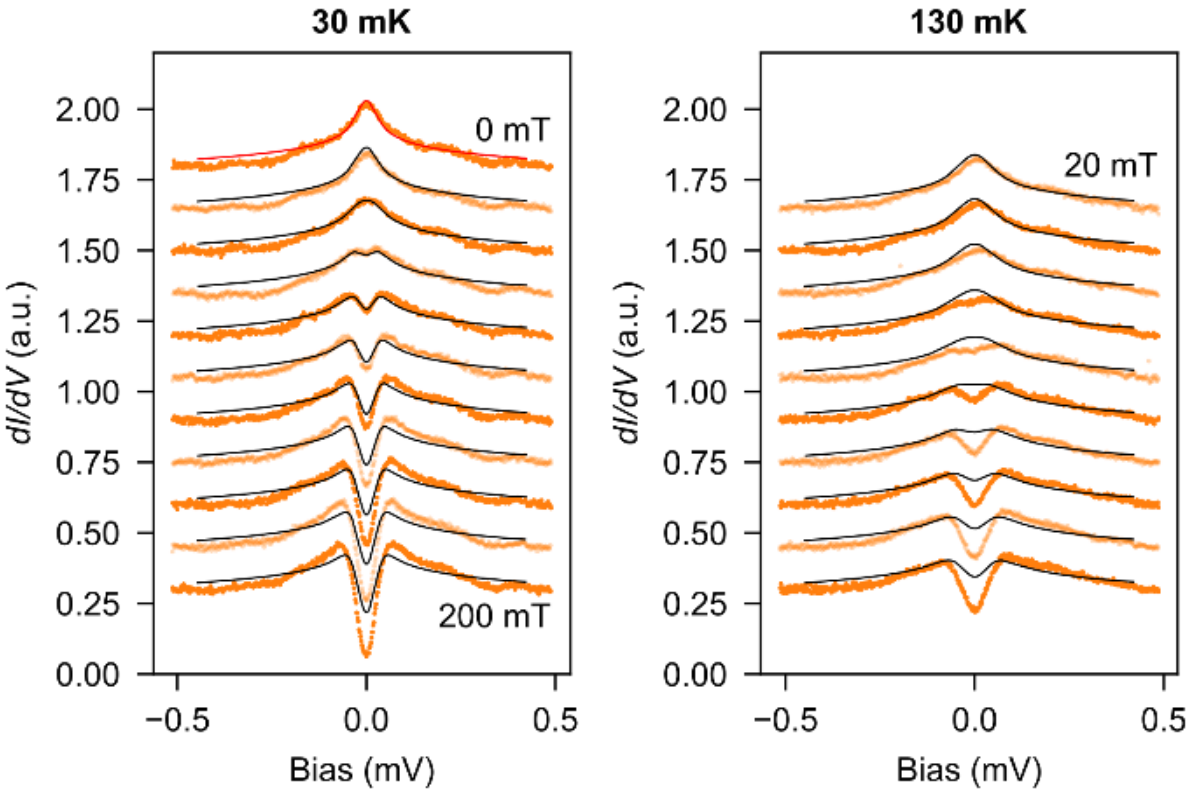

**Extended Data Fig. 4 | Effect of non-optimal Kondo temperature on scaling analysis.** Same data set as in Fig. 3b, but fitted with NRG spectra using a non-optimal Kondo temperature of $T_{\mathrm{K}} = 10$ nK. The global amplitude scaling and constant offset, determined from the spectrum at $T = 30$ mK and $B = 0$, were used for all spectra. Although the assumed Kondo temperature of 10 nK is five orders of magnitude larger than the optimal value of 100 fK, the calculated spectra closely reproduce the experimental series at 30 mK for magnetic fields from 0 to 100 mT and remain in good agreement with the spectra at 130 mK between 0 and 80 mT. This illustrates that good agreement over a restricted temperature and magnetic-field range does not uniquely constrain the Kondo scale.

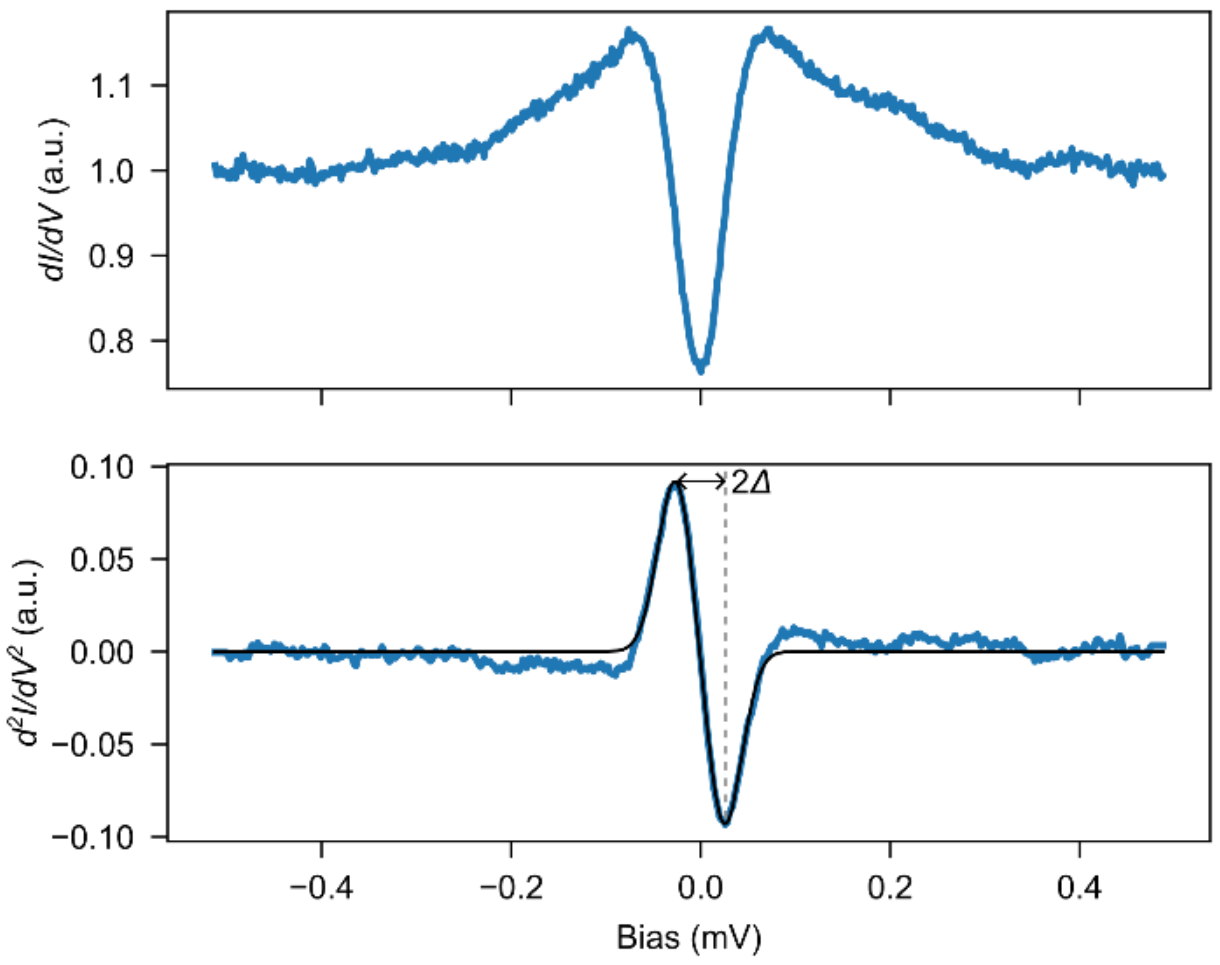

**Extended Data Fig. 5 | Extraction of the Zeeman splitting.** Normalized $dI/dV$ spectrum measured on a standing NTCDA molecule at $T = 30\,\mathrm{mK}$ and $B = 200\,\mathrm{mT}$ ($I_\mathrm{T} = 70\,\mathrm{pA}, V = 1\,\mathrm{mV}, V_\mathrm{mod} = 20\,\mu\mathrm{V}$), together with the corresponding $d^2I/dV^2$ spectrum obtained after applying a Savitzky-Golay filter to the $dI/dV$ data and calculating the numerical derivative. The black curves illustrate Gaussian fits to the peaks at positive and negative bias voltages, which are used to extract the Zeeman splitting energy.

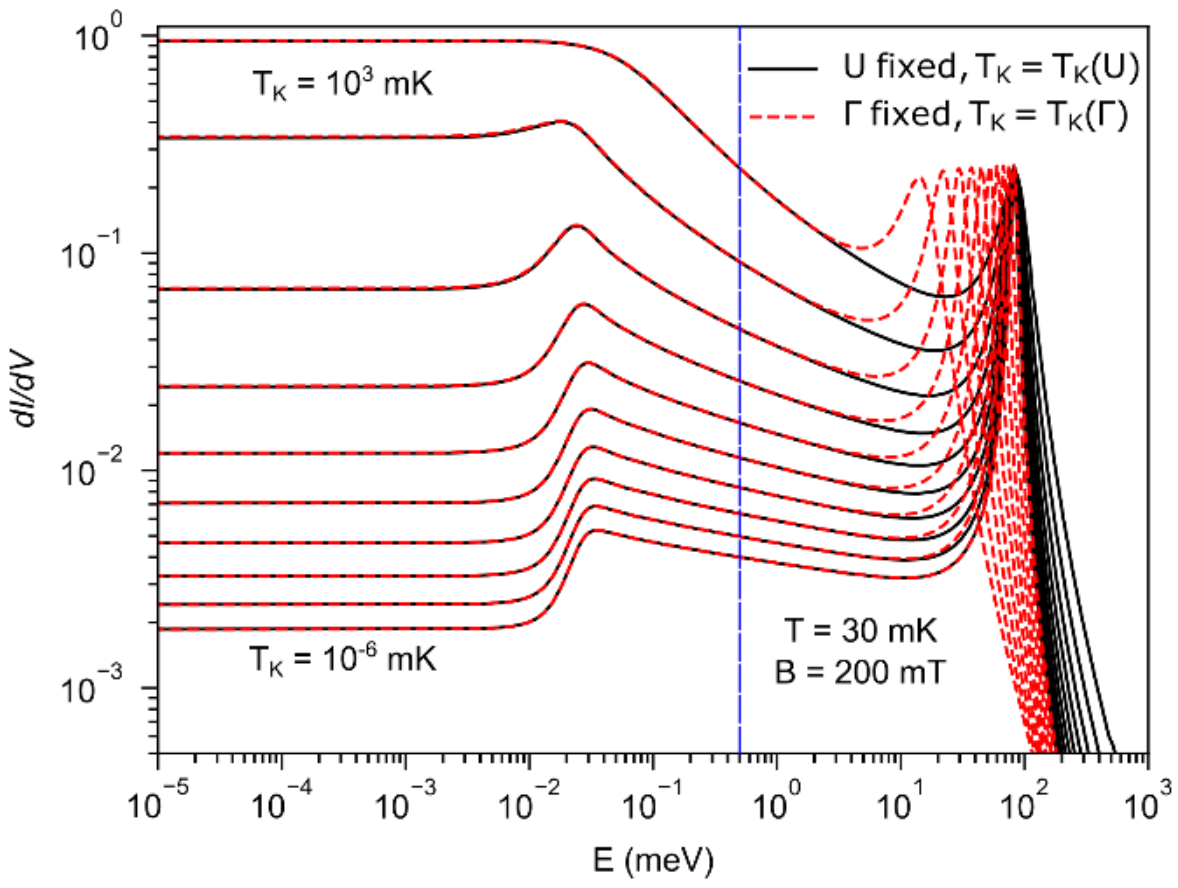

**Extended Data Fig. 6 | Comparison of calculated $dI/dV$ spectra for given $T_K$ at fixed $U$ or fixed $\Gamma$.** Calculated $dI/dV(E = eV)$ spectra at a sequence of Kondo scales ranging from $10^3$ $T_K$ to $10^{-6}$ $T_K$ in decades of 10 by fixing $U$ and varying $\Gamma$ (black solid lines) or fixing $\Gamma$ and varying $U$ (red dashed lines) plotted on a double logarithmic scale for $E > 0$ and at a typical experimental temperature $T = 30$ mK and a typical experimental magnetic field $B = 200$ mT. Vertical dashed blue line: upper bound of experimental voltage 0.5 mV. Despite different high energy features, both approaches yield the same universal physics for the low energy Kondo resonance relevant for the experiments (at $E < 0.5$ meV).

Supplementary Information for

# Persistent Kondo correlations in asymptotically free electron spins

Jeongmin Oh[1,2,3], Theo A. Costi[4], F. Stefan Tautz[1,2,3], Ruslan Temirov[1,2,5], Taner Esat[1,2*]

[1] Peter Grünberg Institute (PGI-3), Forschungszentrum Jülich; Jülich, Germany.

[2] Jülich Aachen Research Alliance (JARA), Fundamentals of Future Information Technology; Jülich, Germany.

[3] Experimentalphysik IV A, RWTH Aachen University; Aachen, Germany.

[4] Peter Grünberg Institute (PGI-2), Forschungszentrum Jülich; Jülich, Germany.

[5] Faculty of Mathematics and Natural Sciences, Institute of Physics II, University of Cologne; Cologne, Germany.

[*]Corresponding author: T.E. (t.esat@fz-juelich.de)

# Table of Contents

# Supplementary Notes

## Supplementary Note 1. Comment on the third-order perturbative approach

Here we assess the determination of the Kondo temperature using a third-order expansion in the exchange coupling, an approach commonly used to describe Kondo spectra in the weak-coupling regime and spin excitations of atoms and molecules on surfaces (*1–4*). The perturbative description of exchange-induced tunnelling anomalies builds on the Anderson–Appelbaum model (*5–7*). In this approach, the differential conductance $G$ can be described perturbatively as a series expansion in the dimensionless coupling $J\rho$, yielding contributions $\propto (J\rho)^2$ from inelastic spin-flip scattering and $\propto (J\rho)^3$ from logarithmic corrections. Including an additive background and an overall amplitude scale factor, the differential conductance can be written as

$$G(V,T,B) = a + b\left[(J\rho)^2 F^{(2)}(V,T,B) + (J\rho)^3 F^{(3)}(V,T,B)\right], \tag{I}$$

where $F^{(2)}$ includes spin-conserving and spin-flip exchange scattering, and $F^{(3)}$ contains logarithmic corrections of the form

$$F^{(3)} \propto \ln\left(\frac{D}{E}\right) \tag{II}$$

where $D$ is a high-energy cutoff and $E = \max(k_{\mathrm{B}}T, |eV|, g\mu_{\mathrm{B}}B)$ is the relevant low-energy scale. The parameters $a$ and $b$ denote the additive background and multiplicative amplitude scale factor, respectively, introduced for the fitting procedure.

The perturbative Kondo scale $T_{\mathrm{K}}^{\mathrm{PT}}$ is defined by the estimate $k_{\mathrm{B}}T_{\mathrm{K}}^{\mathrm{PT}} \approx D\exp(\frac{1}{J\rho})$, which marks the onset of the breakdown of third-order perturbation theory (PT). $T_{\mathrm{K}}^{\mathrm{PT}}$ cannot be related by a universal constant factor to the susceptibility-defined Kondo temperature $T_{\mathrm{K}}$ which is used in the numerical renormalization group (NRG) calculations and the main text. The conversion from $T_{\mathrm{K}}^{\mathrm{PT}}$ to $T_{\mathrm{K}}$ depends on the dimensionless coupling, the cutoff energy $D$ and the prefactor conventions. For the parameters used here, the conversion factors are of order unity (Supplementary Note 2) and therefore cannot account for the many-orders-of-magnitude discrepancy between the PT and NRG estimates of the Kondo scales discussed below.

At zero field, the coupling dependence of the perturbative zero-bias anomaly is primarily encoded in its amplitude. Its full width at half maximum (FWHM) is essentially independent of $T_{\mathrm{K}}^{\mathrm{PT}}$ and varies with the experimental temperature (Supplementary Figure 1a). By contrast, the NRG-calculated FWHM retains a finite, albeit weak, dependence on $T_{\mathrm{K}}$ in the weak-coupling regime (Supplementary Figure 1b). NRG also captures the crossover to strong coupling, where the intrinsic resonance width becomes proportional to $k_{\mathrm{B}}T_{\mathrm{K}}$. The third-order perturbation calculations cannot capture the crossover or describe the strong-coupling regime. These limitations must therefore be considered when interpreting the extracted Kondo scales.

The fitting procedure of Eq. (II) to the experimental data introduces a further limitation through correlations between the exchange coupling, overall amplitude and additive background. The spectrum depends on the combinations $b(J\rho)^2$ and $b(J\rho)^3$, so changes in $J\rho$ can be partly compensated by adjustments of the scale factor $b$ and background $a$. If the cutoff $D$ is also varied, the logarithmic dependence on $D/E$ introduces an additional trade-off between $J\rho$ and $D$. The scale factor $b$ largely controls the overall amplitude, while $J\rho$ controls the relative weights of the second- and third-order contributions. Because $T_{\mathrm{K}}^{\mathrm{PT}}$ depends exponentially on the coupling, even modest changes in the latter can produce large changes in the inferred Kondo temperature. The resulting Kondo scale is therefore very sensitive to the fitting parametrization. Although global comparisons across multiple temperatures and magnetic fields can reduce parameter correlations by constraining the evolution of the line shape, the resulting fits still yield physically inconsistent Kondo scales, as shown below.

Using the same fitting procedure as explained in the main text and methods (where NRG-calculated spectral functions were used), the perturbative analysis (Supplementary Figure 2) yields minima in the fit error near $T_{\mathrm{K}}^{\mathrm{PT}} \approx 1\ K$ for PTCDA and $T_{\mathrm{K}}^{\mathrm{PT}} \approx 100\ \mu K$ for NTCDA (Supplementary Figure 3). Both values exceed the corresponding NRG estimates, $T_{\mathrm{K}} \approx 1\ nK$ and $T_{\mathrm{K}} \approx 100\ fK$, by approximately nine orders of magnitude. Although the pairs of $T_{\mathrm{K}}^{\mathrm{PT}}$ and $T_{\mathrm{K}}$ can be scaled into each other by a single factor, this does not establish a physical equivalence of the models. The minima in Supplementary Figure 3 simply identify the best agreement available within the perturbative model; they do not establish the physical validity of the fitted parameters.

The PTCDA case provides a direct test of the self-consistency of the perturbative approach. Its fitted scale, $T_{\mathrm{K}}^{\mathrm{PT}} \approx 1\ K$, exceeds the experimental temperatures of 30–230 mK and would place the system outside the weak-coupling regime. For $\mathrm{D} = 20\ meV$, the fitted dimensionless coupling is $J\rho \approx -0.184$. The ratio of the third-order scattering contribution $\Gamma^{(3)}$ to the second-order contribution $\Gamma^{(2)}$ can be estimated as (*2*)

$$\frac{\Gamma^{(3)}}{\Gamma^{(2)}} \approx |J\rho| \ln\left(\frac{D}{k_{\mathrm{B}}T}\right). \qquad \text{(III)}$$

This ratio is approximately 1.6 at 30 mK. Perturbation theory is therefore not applicable in this case, because the third-order contribution exceeds the second-order term.

The observed magnetic-field splitting provides an independent consistency check. Using the conversion factor between the PT and NRG definitions of the Kondo scale, $T_{\mathrm{K}}^{\mathrm{PT}} \approx 1\ K$ corresponds to $T_K \approx 1\,\mathrm{K}$ (Supplementary Note 2). Hence, this would place the system deep in the strong-coupling regime at 30 mK. For a spin-1/2 Kondo system with $T_K \approx 1\,\mathrm{K}$, the magnetic splitting criterion gives $B_{\mathrm{c}} \approx \frac{\pi k_{\mathrm{B}} T_{\mathrm{K}}}{4 g \mu_{\mathrm{B}}} \approx 0.6\ T$ for $g \approx 2$, whereas splitting is already experimentally observed near 0.1 T (main-text Figs. 2e and 3a). The extracted Kondo scale from PT is therefore in contradiction with the experimentally observed splitting threshold. The apparent agreement of the PT spectra with the observed splitting does not resolve this contradiction, because PT does not capture the dependence of the splitting threshold on the intrinsic Kondo scale (*2*).

Overall, the third-order fits reproduce prominent spectral features and yield clear RMSE minima, but these minima alone do not establish reliable Kondo temperatures. For PTCDA, the extracted parameters are clearly inconsistent with both the experimental observations and the limits of perturbation theory. These discrepancies may partly arise from differences between the PT and NRG line shapes in the weak-coupling regime (Supplementary Fig. 4). We note, however, that these conclusions apply only to third-order perturbative calculations. Perturbative renormalization-group approaches, which resum logarithmic corrections beyond a fixed-order expansion, may reduce these discrepancies within the weak-coupling regime (*8*, *9*).

## Supplementary Note 2. Definitions of the Kondo temperature in perturbation theory and NRG

The main text and NRG analysis use the susceptibility-based definition of the Kondo temperature $T_{\mathrm{K}}$, specified by $\chi(0) = \frac{(g\mu_{\mathrm{B}})^2}{4k_{\mathrm{B}}T_{\mathrm{K}}}$, where $\chi(0)$ is the zero-temperature, zero-field impurity magnetic susceptibility of the Anderson impurity model. This susceptibility based Kondo scale is well approximated by the Haldane Kondo scale in the strong correlation limit ($U \gg \Gamma$) and close to the symmetric Kondo regime ($\epsilon_0 = -U/2$). In the symmetric Kondo limit, the zero-temperature resonance half width at half maximum (HWHM) is given by $\Gamma_{\mathrm{K}} \approx \frac{\pi}{2} k_{\mathrm{B}}T_{\mathrm{K}}$ (*10*).

The perturbative Kondo scale is defined by the leading-logarithmic estimate $k_{\mathrm{B}}T_{\mathrm{K}}^{\mathrm{PT}} = D\exp(\frac{1}{J\rho})$ (ref. (*2*)), with $J\rho < 0$ for antiferromagnetic exchange. This estimate captures the leading exponential coupling dependence but omits the prefactor that relates it to the susceptibility-based Kondo scale. For a fixed energy cutoff $D = 20\ meV$ in our calculations, including the leading prefactor correction and matching the exchange-coupling conventions, this yields the approximate conversion (*10*):

$$T_{\mathrm{K}} \approx \frac{\sqrt{|J\rho|}}{w} T_{\mathrm{K}}^{\mathrm{PT}}. \tag{IV}$$

Here, $w \approx 0.41$ is the Wilson number (*10*). This conversion is approximate and coupling-dependent, it is not a universal rescaling. The chosen cutoff also affects the conversion when the coupling is inferred from $T_{K}^{\mathrm{PT}}$.

For example, in the case of PTCDA, $T_{\mathrm{K}}^{\mathrm{PT}} \approx 1\ K$ and $J\rho \approx -0.184$, the conversion factor is $\frac{\sqrt{|J\rho|}}{w} \approx 1.05$, giving an approximately one-to-one correspondence between the two Kondo temperature scales. For NTCDA, $T_{\mathrm{K}}^{\mathrm{PT}} \approx 100\ \mu K$ and $J\rho \approx -0.0682$ give a conversion factor of approximately 0.64, corresponding to $T_{\mathrm{K}} \approx 64\ \mu K$.

# Supplementary Figures

## Supplementary Figure 1. Comparison of the zero-bias feature width in perturbation theory and NRG

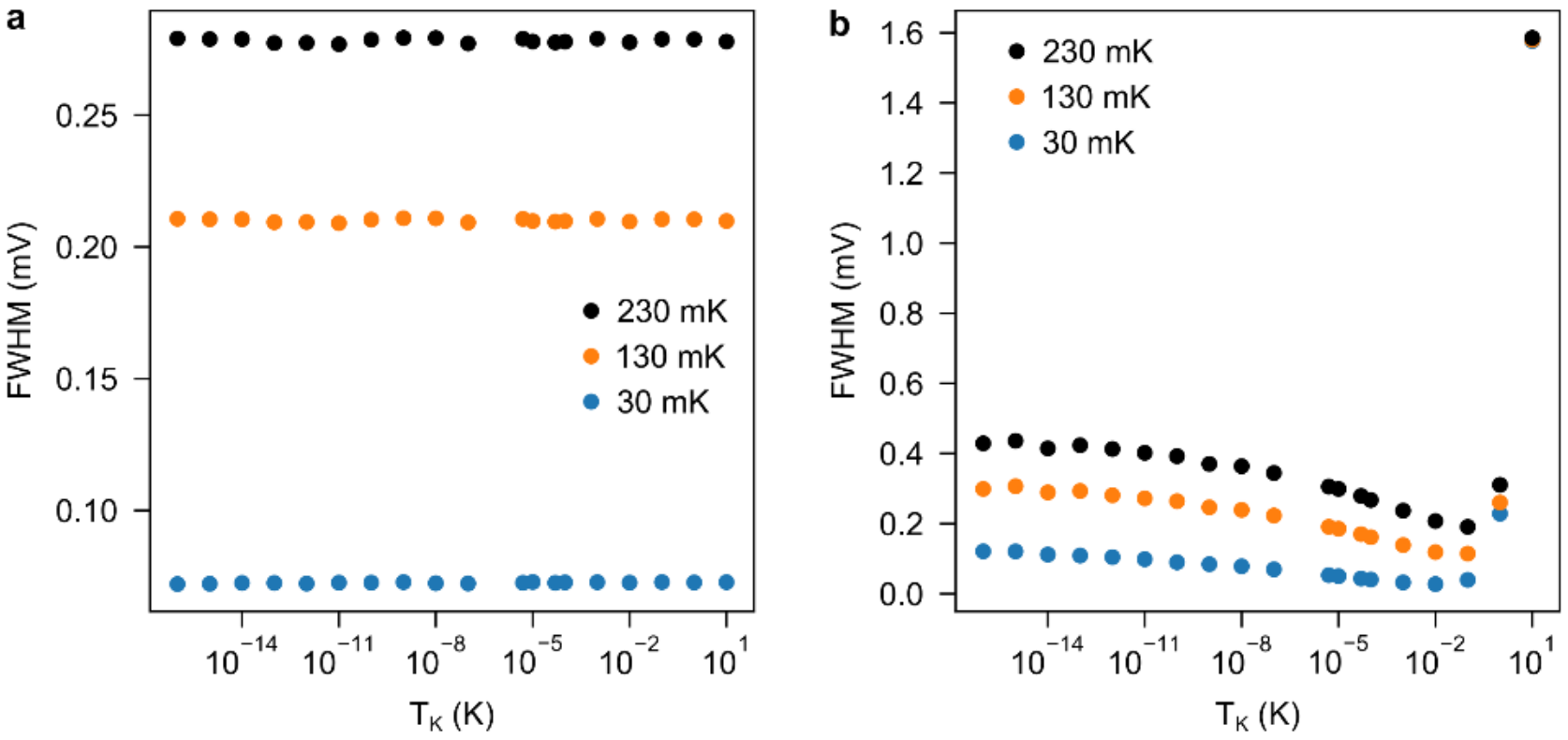

**Supplementary Figure 1 | Comparison of the zero-bias feature width in perturbation theory and NRG. a,** Extracted FWHM of the zero-bias feature calculated within perturbation theory for different Kondo temperatures $T_{\mathrm{K}}$ and experimental temperatures. The FWHM is essentially independent of $T_{\mathrm{K}}^{\mathrm{PT}}$ and instead scales with temperature. **b,** Same as in a, but for FWHM extracted from NRG calculations. A finite, albeit weak, dependence on $T_{\mathrm{K}}$ reflects the presence of an intrinsic low-energy Kondo scale even in the weak-coupling regime. The upturn in the FWHM as $T_K$ becomes comparable to and exceeds the fixed experimental temperature marks the crossover from weak to strong coupling regime.

# Supplementary Figure 2. Scaling analysis of the Kondo temperature using perturbation theory

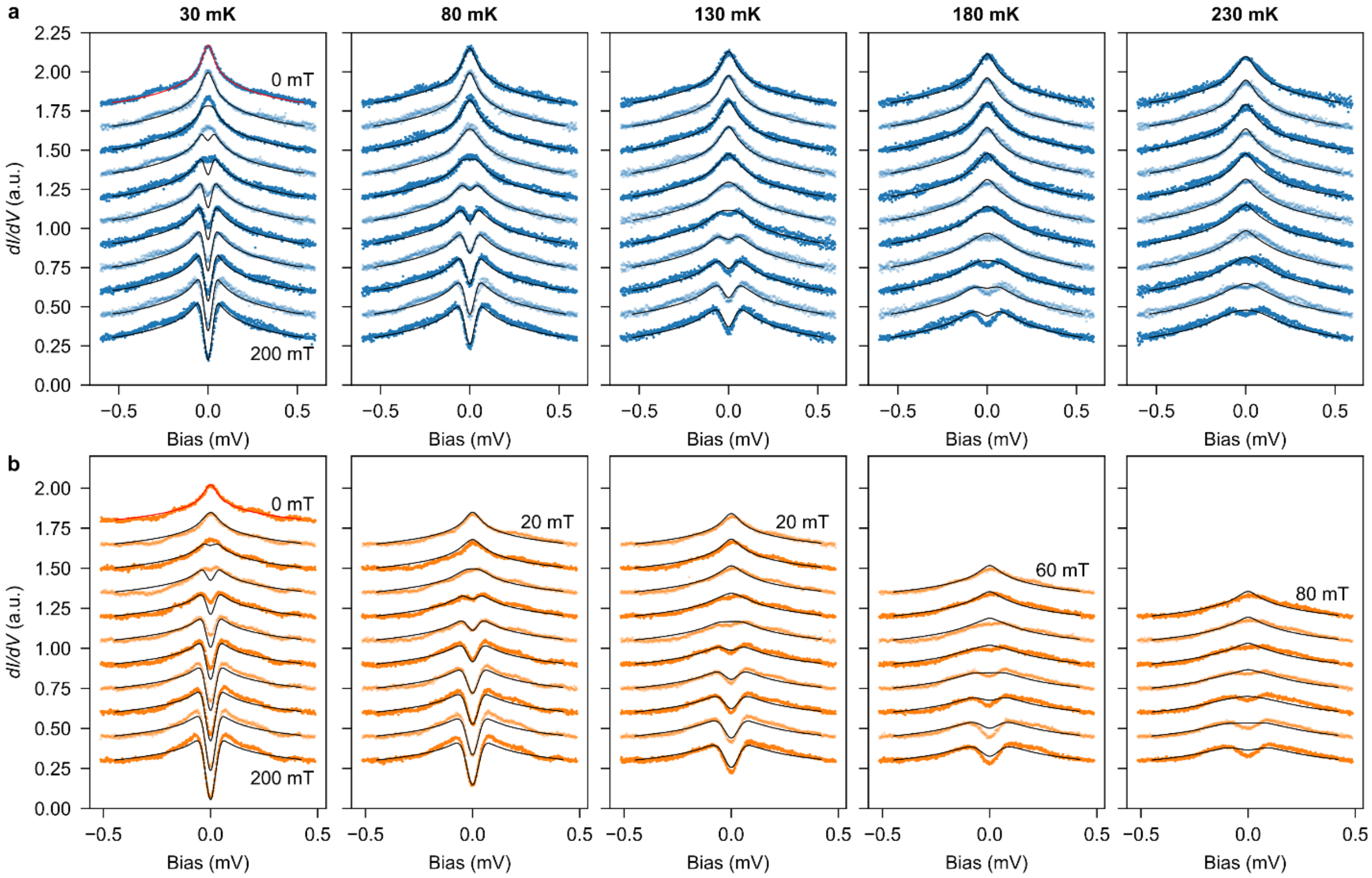

**Supplementary Figure 2 | Scaling analysis of the Kondo temperature using perturbation theory. a,** Same data set as in Fig. 3a, but analyzed using perturbation theory for spectra measured on a standing PTCDA molecule. The solid lines show the perturbative spectra yielding the best overall agreement with the experimental data for a Kondo temperature of $T_{\mathrm{K}}^{\mathrm{PT}} = 1\,\mathrm{K}$. **b,** Same analysis as in **a**, but for a standing NTCDA molecule. The solid lines show the perturbative spectra yielding the best overall agreement with the experimental data for $T_{\mathrm{K}}^{\mathrm{PT}} = 100\,\mu\mathrm{K}$.

# Supplementary Figure 3. Kondo temperatures extracted from global fits using NRG and perturbation theory

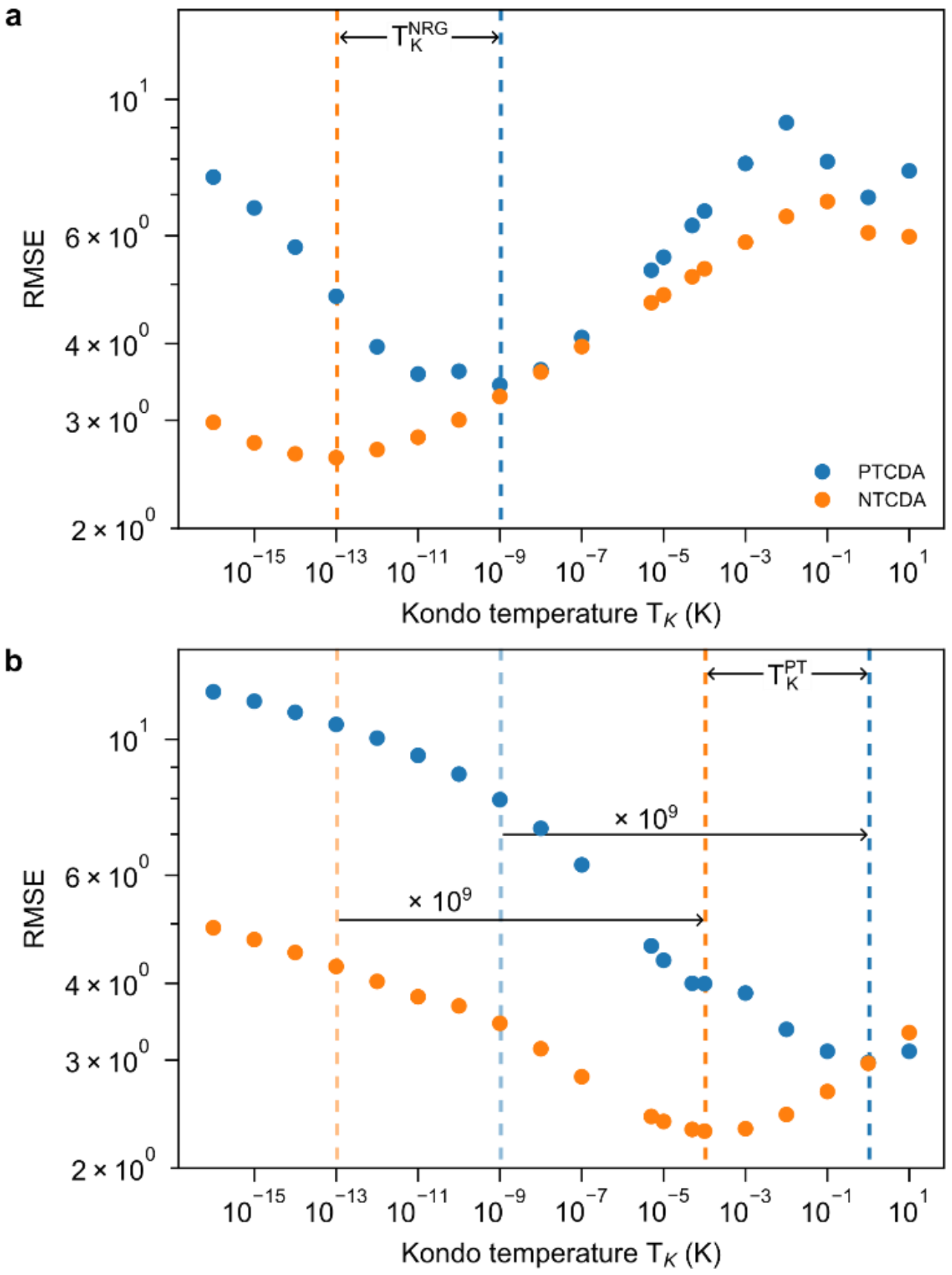

**Supplementary Figure 3 | Kondo temperatures extracted from global fits using NRG and perturbation theory. a,** Root mean square error (RMSE) between the experimental data and the corresponding NRG spectra across the full data set shown in Fig. 3, plotted as a function of the Kondo temperature $T_K$. A minimum is observed at $T_K \approx 1\,\text{nK}$ for PTCDA and $T_K \approx 100\,\text{fK}$ for NTCDA, indicating a unique optimum in each case. The data are identical to those in Fig. 4 of the main text, but the vertical axis range has been adjusted to facilitate visual comparison with panel **b**. **b,** Same analysis as in **a**, but using perturbation theory instead of NRG. While a minimum in the RMSE is also observed, the Kondo temperatures yielding the best overall agreement differ substantially from those obtained using NRG. The corresponding best-fit spectra are shown in Supplementary Figure 2. The absolute RMSE values of the two approaches are not directly comparable and should therefore not be interpreted as a measure of their relative accuracy. Instead, the RMSE minima serve to identify the optimal Kondo temperature within each approach.

# Supplementary Figure 4. Comparison between NRG and perturbation theory line shapes

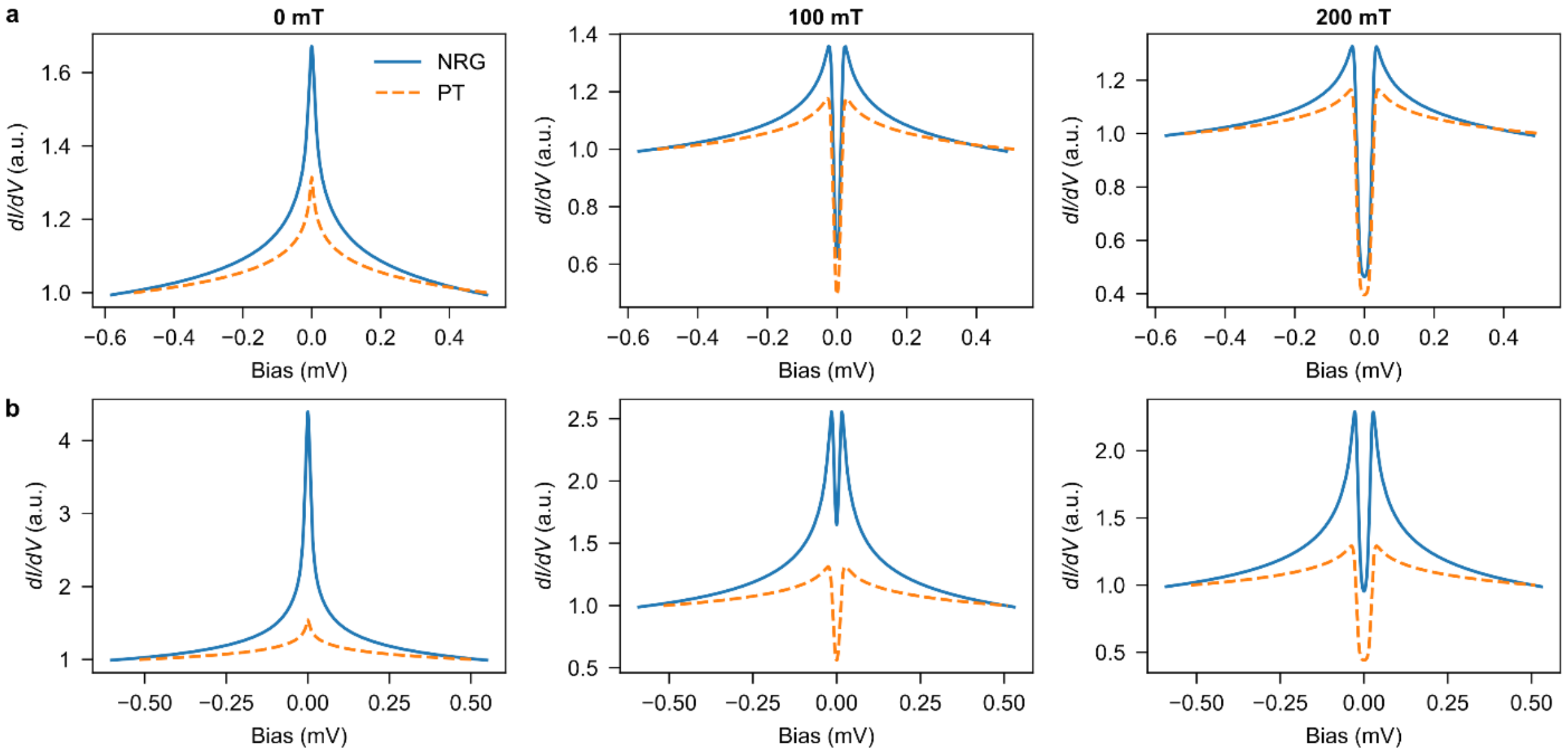

**Supplementary Figure 4 | Comparison between NRG and perturbation theory line shapes.** **a,** Numerical renormalization group (blue) and perturbation theory (orange) spectra calculated for $T_{\mathrm{K}} = 1$ nK at different magnetic fields. From left to right, the panels correspond to magnetic fields increasing from 0 to 200 mT in 100 mT steps. All spectra are normalized at 0.6 mV for comparison. The experimental temperature is set to 30 mK for both calculations. **b,** Same as **a**, but for a Kondo temperature of $T_{\mathrm{K}} = 1$ mK.